\pdfoutput=1
\documentclass[
 reprint,
 superscriptaddress,
 amsmath,amssymb,
 aps,
]{revtex4-2}

\usepackage[T1]{fontenc}
\usepackage{graphicx}
\usepackage{dcolumn}
\usepackage{bm}
\usepackage[table]{xcolor}
\usepackage{listings}
\usepackage{subcaption}
\usepackage{xspace}
\usepackage{hyperref}
\hypersetup{
    colorlinks=true,
    citecolor=teal,
    linkcolor=magenta,
    urlcolor=magenta,
    pdftitle={QuantumBenchPhase: A quantum simulation and benchmarking library for generating phase diagrams},
    pdfauthor={Adam Godel, Adrian Acosta, Maggie Bao, Connor Howe, Shannen Espinosa, Sarah Chehade, Vardaan Sahgal, Joan \'Etude Arrow, Brian J. McDermott},
    pdfsubject={Quantum benchmarking with phase diagrams},
    pdfkeywords={quantum benchmarking, phase diagrams, VQE, IQPE, DMRG, error mitigation, HamLib}
}

\begin{document}

\newcommand{\ours}{QBP\xspace}
\lstdefinelanguage{yaml}{
    basicstyle=\ttfamily\footnotesize\color{black},
    sensitive=false,
    morecomment=[l]{\#},
    commentstyle=\color{gray},
    emph={
      spin,n_dims,lattice_shape,sites_per_cell,
      sublattices,lattice_vectors,sublattice_positions,
      terms,kind,sublattice,coefficient,
      from,to,offsets,hermitian_partner
    },
    emphstyle=\color{blue},
    literate=
      *{-}{{{\color{black}-}}}1
       {A:}{{{\color{blue}A{\color{black}:}}}}2
       {B:}{{{\color{blue}B{\color{black}:}}}}2
}

\title{QuantumBenchPhase: \\ A quantum simulation and benchmarking library for generating phase diagrams}

\author{Adam Godel}
\email{adam.g@thewiser.org}
\affiliation{The Washington Institute for STEM, Entrepreneurship and Research, Washington, DC 20036, USA}
\affiliation{Boston University, Boston, Massachusetts 02215, USA}

\author{Adrian Acosta}
\email{adrian.a@thewiser.org}
\affiliation{The Washington Institute for STEM, Entrepreneurship and Research, Washington, DC 20036, USA}
\affiliation{Integration Innovation, Inc., Arlington, Virginia 22202, USA}

\author{Maggie Bao}
\email{maggie.b@thewiser.org}
\affiliation{The Washington Institute for STEM, Entrepreneurship and Research, Washington, DC 20036, USA}
\affiliation{Massachusetts Institute of Technology, Cambridge, Massachusetts 02139, USA}

\author{Connor Howe}
\email{connor.h@thewiser.org}
\affiliation{The Washington Institute for STEM, Entrepreneurship and Research, Washington, DC 20036, USA}
\affiliation{University of Minnesota, Minneapolis, Minnesota 55455, USA}

\author{Shannen Espinosa}
\email{shannen.e@thewiser.org}
\affiliation{The Washington Institute for STEM, Entrepreneurship and Research, Washington, DC 20036, USA}
\affiliation{Northeastern University, Boston, Massachusetts 02115, USA}

\author{Sarah Chehade}
\author{Vardaan Sahgal}
\affiliation{The Washington Institute for STEM, Entrepreneurship and Research, Washington, DC 20036, USA}

\author{Joan \'Etude Arrow}
\author{Brian J. McDermott}
\affiliation{Naval Nuclear Laboratory, Schenectady, New York 12301, USA}

\date{December 15, 2026}

\begin{abstract}
Application-oriented quantum benchmarking increasingly centers on Hamiltonians rather than hardware metrics, but a Hamiltonian alone is not a benchmark. Rather, it must be mapped, swept across a parameter family, executed, and reduced to an observable. We argue that \emph{phase diagrams} naturally organize this workflow, asking whether a method reproduces the shape of an entire parameterized family---including, where one exists, the subtle boundary at which behavior changes---rather than a single circuit. We present QuantumBenchPhase (\ours), a modular open-source Python library that configures this entire workflow in one command. \ours features several built-in models, simulation methods such as the variational quantum eigensolver (VQE), iterative quantum phase estimation (IQPE), and the density matrix renormalization group (DMRG), multiple boundary conditions, parallelism, and error mitigation, and ingests any HamLib Hamiltonian; new models, methods, and physical investigations are configurable via serialized data files. For error mitigation, \ours implements dynamical decoupling to suppress dephasing from slow, quasi-static noise during idle time, zero-noise extrapolation to correct for gate errors, and M3 to correct for readout errors. These strategies share a common interface, so additional mitigation techniques can be added modularly as they become relevant. Because model, geometry, observable, method, backend, and mitigation are independent parameters in one specification, a single change isolates one variable, and quantum results can be evaluated against classical simulation or exact references.

Across various problem families and every execution mode, VQE reproduces the analytic Haldane energy landscape to a mean absolute error of $0.90$ against DMRG's $0.011$, while a single-qubit band-structure run under device noise holds VQE's mean error to $0.013$ against IQPE's $0.036$. Hubbard spin structure factors recover its paramagnetic, ferromagnetic, and antiferromagnetic phases, site densities separate hard-wall from soft-confinement boundaries, and the same specification runs on IQM Garnet, where our error mitigation functionalities cut mean energy error from $2.08$ to $0.79$. We use the same interface to demonstrate scans over HamLib's molecular hydrogen, transverse-field Ising chain, and 3-SAT Hamiltonians, resolving on hardware where a fixed instance family crosses out of satisfiability, to within $0.10$ clauses.

\end{abstract}

\maketitle

\setcounter{topnumber}{3}
\setcounter{totalnumber}{4}
\setcounter{bottomnumber}{0}
\renewcommand{\topfraction}{0.95}
\renewcommand{\dbltopfraction}{0.95}
\renewcommand{\bottomfraction}{0.0}
\renewcommand{\textfraction}{0.05}
\renewcommand{\floatpagefraction}{0.7}
\renewcommand{\dblfloatpagefraction}{0.7}

\section{Introduction}

The field of quantum benchmarking has long sought the development of metrics that assess the performance of quantum computational tools in solving computationally difficult problems~\cite{benchmarking-review, practical-benchmarking}. Such benchmarks are critical in distinguishing genuine progress from improvements that arise from particular implementations or hardware optimizations. Especially in the noisy intermediate-scale quantum (NISQ) era~\cite{nisq}, limited device capabilities make it difficult to infer the practical computational performance from hardware metrics alone.

Recent work has increasingly emphasized application-oriented benchmarks that focus on the high-level ability of a device to solve a specific problem rather than the low-level hardware metrics. One such framework is HamPerf~\cite{hamperf}, which makes the Hamiltonian problem---rather than a specific circuit, algorithm, or hardware metric---the unit of benchmarking. The HamLib~\cite{hamlib} dataset referenced in HamPerf supports this approach by providing a large suite of problem Hamiltonians containing challenging problems of interest for quantum computing. Each problem corresponds to families of qubit-mapped Hamiltonians generated across a scan of model parameters, enabling benchmarks that evaluate performance over a range of related problem instances, rather than on a single circuit.

However, a collection of benchmarking Hamiltonians alone does not provide a complete benchmarking workflow. Prior libraries have implemented benchmarking tools for a subset of HamLib or stages of the evaluation process~\cite{qed-c}, but researchers must still construct custom infrastructure to load or generate Hamiltonians, configure simulation methods and parameters, execute experiments across different backends, and develop aggregation scripts for performance visualization. In other words, there does not yet exist an approachable software platform that facilitates the \emph{end-to-end} benchmarking across \emph{any} arbitrary HamLib Hamiltonians, custom physical models, quantum and classical algorithms, and various execution environments. The most informative way to organize and interpret parameterized Hamiltonian benchmarks remains an open question.

In this work, we propose \emph{phase diagrams} to provide a natural framework for organizing such benchmarks. A phase diagram measures an observable across a scan of one or two parameters, tracing how a system behaves over an entire parameterized family. Rather than evaluating a computational method on isolated problem instances, a method is measured by whether it reproduces the \emph{shape} of that landscape. Some runs contain a genuine phase boundary at which behavior changes sharply, which is the most demanding feature to recover; others vary smoothly and instead test a method across a parameter range. We treat both as benchmarks, and we report accuracy on the observable itself. This representation provides an intuitive visual summary of accuracy and robustness on a problem family while revealing potential failures across physical parameters, system sizes, algorithm configurations, or hardware.

As an example, consider the \emph{Haldane model}~\cite{haldane}, a tight-binding model crucial in condensed matter physics as the foundational topological insulator. Its Hamiltonian is non-interacting, so it is analytically solvable in its base form of a 2D honeycomb lattice with two sublattices and periodic boundary conditions. Hence benchmarking over its different possible phase diagrams is a verifiable task, and simulating it precisely is a first step for quantum computational tools. Beyond that, a broader range of more complicated, analytically unsolvable variants can be used as a benchmark; for example, imposing specific open boundary conditions or combining it with a more complicated model such as the Hubbard model~\cite{hubbard} to form the Haldane-Hubbard model~\cite{haldane_hubbard}.

Many of these phase-boundary effects are quite subtle, making them potentially challenging for a simulation method to capture. Reproducing these features can expose limitations that would not otherwise be seen. Phase-diagram generation therefore becomes a relevant benchmark for quantum computation, where Hamiltonian simulation methods remain an area of great interest~\cite{vqe, iqpe}. We note that phase-diagram prediction has already been used as a benchmark for classical machine-learning techniques, namely machine-learned interatomic potentials~\cite{ml-phase}.

It is not enough to demonstrate that a quantum algorithm outperforms exact diagonalization, whose computational and memory costs grow exponentially with system size. Establishing quantum advantage requires comparison against the best available classical methods. We therefore include the well-established density matrix renormalization group (DMRG)~\cite{White1993DMRG} in our platform as the competitive classical baseline for many-body Hamiltonian simulation.

Although motivated by quantum simulation, our approach of benchmarking phase diagrams does not apply strictly to physical models. For example, 3-SAT, the boolean satisfiability problem with three literals per clause, can be parameterized by its ratio of the number of clauses to the number of variables; in turn, problem instances near a critical ratio are substantially harder to solve. This can also serve as a phase diagram to evaluate the critical point of problem hardness with respect to algorithmic or platform-based shortcomings. 

We launch \ours with the following features:
\begin{itemize}
    \item We develop a custom, lattice-aware YAML~\cite{yaml} encoding scheme for fermionic Hamiltonians of different models to easily facilitate the generation of different phase diagrams. We launch with six built-in models, each available on several lattices, as well as a tunable model registration feature.
    \item We provide lattice-aware support for open and periodic boundary conditions, enabling users to benchmark both bulk and finite-geometry behavior within the same model family. Periodic boundary conditions facilitate comparison with analytically known bulk phase diagrams, while open boundary conditions allow users to investigate finite-size effects, edge localization, and boundary modes in topological Hamiltonians.
    \item We launch three general fermion-to-qubit mappings for encoded models, as well as support for HamLib~\cite{hamlib} or a custom set of qubit-mapped Hamiltonians if the user already has a more optimal qubit mapping.
    \item We support an analytic exact diagonalization~\cite{Weibe2008} mode for verification, and three simulation algorithms: the variational quantum eigensolver (VQE)~\cite{vqe}, iterative quantum phase estimation (IQPE)~\cite{iqpe}, and the density matrix renormalization group (DMRG)~\cite{White1993DMRG}.
    \item We support a plethora of error mitigation techniques for noisy quantum simulation: M3 matrix-free measurement error mitigation~\cite{mthree} for readout correction, dynamical decoupling (DD)~\cite{DD} for idle-time decoherence suppression, and zero-noise extrapolation (ZNE)~\cite{ZNE} for gate error mitigation.
    \item We enable 2D, 3D, and heatmap plotting modes, including an interactive window to view plots, and functionality to locally save full experiment logs and plot files.
\end{itemize}

\ours is available as an open-source Python library and command-line tool and can be installed using the Python Package Index (PyPI)~\cite{pypi}. You can find the \ours documentation here:
\begin{center}
    \href{https://quantumbenchphase.org}{\texttt{quantumbenchphase.org}}
\end{center}

\section{Preliminaries}

This section outlines the theoretical background of the Haldane and Hubbard models on a honeycomb lattice, which serve as this paper's case studies for models that can be simulated with \ours. We also detail the three algorithms our library supports: two quantum simulation algorithms---the variational quantum eigensolver (VQE)~\cite{vqe} and iterative quantum phase estimation (IQPE)~\cite{iqpe}---as well as the classical density matrix renormalization group (DMRG)~\cite{White1993DMRG}.

\subsection{The Haldane model on a honeycomb lattice}

\begin{figure}[!t]
\centering
\includegraphics[width=0.9\linewidth]{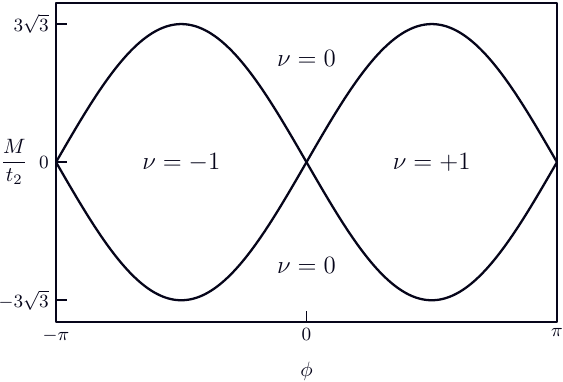}
\caption{Canonical phase diagram of the Haldane model at half filling, plotting $M/t_2$ against the next-nearest-neighbor hopping phase $\phi$. The sinusoidal boundaries $M/t_2 = \pm 3\sqrt{3}\sin\phi$ enclose two topologically nontrivial lobes with Chern numbers $\nu = \pm 1$, separated from the trivial insulator ($\nu = 0$).}
\label{fig:haldane-phase}
\end{figure}

Our version of the Haldane model~\cite{haldane} describes spinless fermions on a honeycomb lattice with two sublattices, $A$ and $B$, and one fermionic orbital per lattice site (this structure is depicted on the right side of Figure~\ref{fig:haldane_yaml}). The model is \textit{spinless}: the fermionic operators carry no spin index, and each site can either be unoccupied or occupied by one fermion. Fermions, such as electrons, hop between nearest-neighbor sites with amplitude $t_1$ and between next-nearest-neighbor sites with amplitude $t_2 e^{\pm i \phi} \in \mathbb{C}$, where $\phi$ is the phase factor acquired by hopping, whose sign depends on the orientation of the hopping. A staggered onsite potential $\pm M \in \mathbb{R}$ distinguishes the two sublattices.

The Haldane Hamiltonian can be written as
\begin{equation}\label{eq:haldane-hamiltonian}
\begin{split}
H = {} & M\sum_i \xi_i c_i^\dagger c_i - t_1 \sum_{\langle i,j \rangle} \left( c_i^\dagger c_j + \text{h.c.} \right) \\
       & - t_2 \sum_{\langle \langle i,j\rangle \rangle} \left( e^{i \nu_{ij} \phi} c_i^\dagger c_j + \text{h.c.} \right),
\end{split}
\end{equation}
where $\xi_i = +1$ on sublattice $A$ and $-1$ on sublattice $B$, and $\nu_{ij} = \pm 1$ encodes the chirality of the next-nearest-neighbor hopping. $c_i^\dagger$ and $c_j$ are standard fermionic creation and destruction operators respectively, and $\text{h.c.}$ denotes the Hermitian conjugate of the hopping term it accompanies. $\langle\cdot,\cdot\rangle$ denotes a pair of nearest neighbors and $\langle\langle \cdot,\cdot\rangle\rangle$ denotes a pair of next-nearest neighbors.

The canonical phase diagram for the Haldane model, as presented in Figure~\ref{fig:haldane-phase}, plots $M / t_2$ against $\phi$. The quantum Hall effect quantizes a two-dimensional system's transverse conductivity in integer multiples of $e^2/h$ while its bulk stays insulating, and the Haldane model realizes it at zero net magnetic flux, with the time-reversal symmetry broken by the complex next-nearest-neighbor hopping competing against the trivial band insulator favored by the sublattice mass $M$. Zero-field quantum Hall effect phases occur if $\left|M / t_2\right| < 3\sqrt{3} \left|\sin{\phi}\right|$, causing the phase boundary to appear as two sinusoidal waves symmetric across the $x$-axis.

\begin{figure}[!t]
\centering
\includegraphics[width=0.9\linewidth]{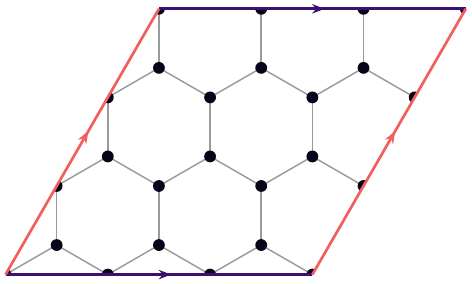}
\caption{A parallelogram slice of a honeycomb lattice, spanned by two lattice vectors used to realize periodic boundary conditions for a honeycomb lattice model. Matching arrowheads identify opposite edges: a bond leaving one side re-enters at the corresponding point on the opposite side.}
\label{fig:haldane-pbc-parallelogram}
\end{figure}

We consider the Haldane model as an $m \times n$ honeycomb lattice with periodic boundary conditions (PBCs), where $m,n$ denote the number of unit cells in a given direction. As a honeycomb lattice, we conserve PBCs by considering a slice of the lattice as a parallelogram, where edges exiting the parallelogram on one side ``wrap around'' to the opposite side of the parallelogram, as depicted in Figure~\ref{fig:haldane-pbc-parallelogram}. Note that a finite $m \times n$ cluster samples the Dirac points $K$ and $K'$, where the Haldane gap closes, only when $3$ divides both $m$ and $n$; other clusters resolve the surrounding energy landscape rather than the gap closing itself.

The Haldane Hamiltonian is quadratic in the fermionic operators, so diagonalizing it on a finite lattice with $N=m\times n$ total unit cells yields $2N$ spinless single-particle eigenmodes with energies $\varepsilon_1 \leq \varepsilon_2 \leq \cdots \leq \varepsilon_{2N}$, depending only on $t_1$, $t_2$, $\phi$, and $M$. We define $\gamma_k^\dagger$ as the creation operator for the $k$-th single-particle eigenmode (energy $\varepsilon_k$), a linear combination of the site operators $c_i^\dagger$ that diagonalizes $H$. Every term in $H$ is of the form $c_i^\dagger c_j$, so the total particle number operator $\hat{N} = \sum_i c_i^\dagger c_i$ commutes with $H$. Consequently, the many-body Hilbert space splits into fillings labeled by an \emph{occupation number} $N_\text{occ} \in \{0, 1, \dots, 2N\}$, and $H$ is block-diagonal across them. Within each sector, the ground state is obtained by occupying the $N_\text{occ}$ lowest-energy modes,
\begin{equation}
\lvert \Psi_{N_\text{occ}} \rangle = \prod_{k=1}^{N_\text{occ}} \gamma_k^\dagger \lvert 0 \rangle,
\end{equation}
giving different energy values at each occupation number manifesting as an incrementing cutoff of a sum. Concretely,
\begin{equation}
E_{N_\text{occ}} = \sum_{k=1}^{N_\text{occ}} \varepsilon_k.
\end{equation}
The canonical Haldane phase diagram shown in Figure~\ref{fig:haldane-phase} corresponds to the half-filled sector $N_\text{occ} = N$, where the lower band is completely filled and the upper band empty, but other fillings qualitatively probe different ground states of the same Hamiltonian.

\begin{figure}[!t]
\centering
\includegraphics[width=\linewidth]{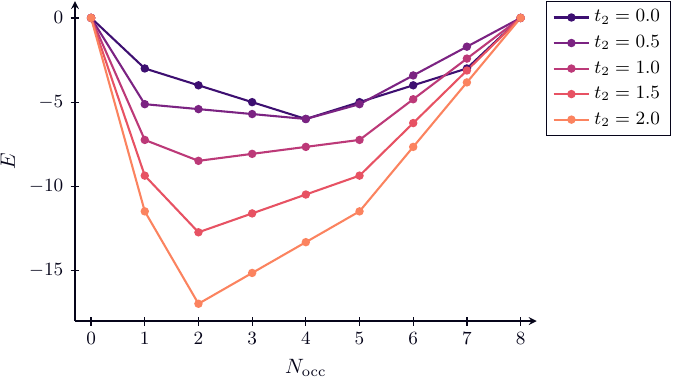}
\caption{Ground-state energy of a $2\times2$ Haldane lattice against occupation number, swept over different values of the next-nearest-neighbor hopping $t_2$ with $t_1=1$, $\phi=\pi/4$, and $M=0$.}
\label{fig:haldane-nocc-t2}
\end{figure}

This makes $N_\text{occ}$ a natural parameter alongside the model-specific parameters. Fixing $t_1$, $\phi$, and $M$, and varying $N_\text{occ}$ against $t_2$, for instance, traces how the many-body ground-state energy responds to the time-reversal-breaking hopping at each filling, exposing structure that is invisible in the half-filled phase diagram alone. Figure~\ref{fig:haldane-nocc-t2} shows this scan, computed by exact diagonalization, for a $2 \times 2$ Haldane lattice.

Since the Haldane model is non-interacting, its ground-state energies can be precisely found by diagonalizing its single-particle Hamiltonian manifested as a $2N \times 2N$ matrix. This makes it efficiently solvable on a classical computer and not particularly interesting in terms of a potential utility for quantum simulation. However, the Haldane model is closely related to the Hubbard model, which is much harder to solve classically, and boundary conditions can be imposed to make the simulation much more difficult. We believe the Haldane model is a good segue to more complicated models that are better suited for quantum benchmarking.

\subsubsection{Open boundary conditions and quantum-dot geometries}
\label{sec:open-boundary-conditions}

For our Haldane model case study, the periodic formulation above can be extended to finite quantum-dot geometries with open boundary conditions. In the main text, we focus on two configurations: a hard-wall dot (a finite flake with a physical open boundary) and a soft-confinement dot (a larger finite flake with an internal radial onsite potential). We also implemented a topological-interface dot (a finite flake with a spatially varying Semenoff mass profile), which is discussed in Appendix~\ref{sec:contributions}. Together, these constructions extend the Haldane phase-diagram workflow beyond translationally invariant bulk systems and into finite, spatially structured geometries.

\paragraph{Hard-wall Haldane quantum dot.}

We first construct a finite honeycomb flake by retaining only the lattice sites inside a chosen mask. \ours supports two mask geometries: a \emph{rectangle}, which retains an inner $L_x \times L_y$ block of unit cells of a larger parent lattice, and a \emph{disk}, which retains only sites whose positions lie within an outer radius $R_{\mathrm{out}}$ of a selected center $\mathbf{r}_0$. The retained set $\mathcal{S}$ is denoted as
\begin{equation}
    \mathcal{S}_{R_{\mathrm{out}}}
    =
    \left\{
        i:
        \left\lVert
            \mathbf{r}_i-\mathbf{r}_0
        \right\rVert
        \leq R_{\mathrm{out}}
    \right\},
    \label{eq:hard-wall-mask}
\end{equation}
The onsite and hopping terms in Equation~\eqref{eq:haldane-hamiltonian} are restricted to the retained sites. A nearest- or next-nearest-neighbor hopping is included only when both endpoints belong to $\mathcal{S}_{R_{\mathrm{out}}}$. Bonds that would leave the finite flake are omitted rather than wrapped to the opposite side, so the lattice termination acts as a hard-wall boundary.

Open boundary conditions break translational symmetry, so crystal momentum is no longer conserved and therefore cannot label the Hamiltonian's eigenstates. Unlike the periodic system, the Hamiltonian cannot be decomposed into independent momentum-space Bloch Hamiltonians. For a flake containing $N_s$ retained sites, we instead construct and diagonalize the full $N_s\times N_s$ single-particle Hamiltonian in the real-space site basis. The Hamiltonian remains quadratic and particle-number conserving, so the many-body ground-state energy for an occupation number $N_{\mathrm{occ}}$ is obtained by filling the $N_{\mathrm{occ}}$ lowest single-particle eigenmodes:
\begin{equation}
    E_{N_{\mathrm{occ}}}
    =
    \sum_{k=1}^{N_{\mathrm{occ}}}
    \varepsilon_k.
\end{equation}
The hard-wall dot is consequently still exactly verifiable for tractable system sizes, while removing the momentum-space simplifications available under periodic boundary conditions.

Open boundaries also expose spatial observables that are absent from a purely bulk phase diagram. For a normalized single-particle eigenstate $\lvert\psi_k\rangle$, we calculate the probability density on lattice site $i$ as
\begin{equation}
    \rho_i^{(k)}
    =
    \left|
        \langle i \vert \psi_k\rangle
    \right|^2,
    \qquad
    \sum_i \rho_i^{(k)}=1.
    \label{eq:state-density}
\end{equation}
To quantify localization near the physical boundary, we define an outer shell
\begin{equation}
    \mathcal{E}
    =
    \left\{
        i:
        r_i \geq r_{\max}-w_{\mathrm{edge}}
    \right\},
\end{equation}
where
\begin{equation}
    r_i
    =
    \left\lVert
        \mathbf{r}_i-\mathbf{r}_0
    \right\rVert,
    \qquad
    r_{\max}=\max_i r_i,
\end{equation}
and $w_{\mathrm{edge}}$ is the chosen shell width. The edge participation of eigenstate $k$ is
\begin{equation}
    P_{\mathrm{edge}}^{(k)}
    =
    \sum_{i\in\mathcal{E}}
    \rho_i^{(k)}.
    \label{eq:edge-participation}
\end{equation}
A value near unity indicates that the eigenstate is concentrated near the perimeter of the dot, while a smaller value indicates greater support in the interior.

The hard-wall configuration tests whether a simulation method can reproduce both bulk spectral information and finite-size boundary signatures associated with the same Hamiltonian. In particular, the periodic system can exhibit a closing and reopening of its bulk gap at a topological transition, while the open-boundary system can contain low-energy states within the corresponding bulk gap.

\paragraph{Soft-confinement Haldane quantum dot.}

We next embed an effective quantum dot inside a larger finite Haldane flake by introducing a smooth radial onsite potential,
\begin{equation}
    V(r)
    =
    \frac{V_0}{2}
    \left[
        1+
        \tanh
        \left(
            \frac{r-R_{\mathrm{dot}}}{\xi}
        \right)
    \right].
    \label{eq:soft-confinement-potential}
\end{equation}
Here, $R_{\mathrm{dot}}$ determines the effective dot radius, $V_0$ sets the confinement-barrier height, and $\xi$ controls the spatial width or softness of the transition. The potential approaches zero well inside the dot and approaches $V_0$ in the surrounding region. The Hamiltonian becomes
\begin{equation}
    H_{\mathrm{soft}}
    =
    H_{\mathrm{Haldane}}
    +
    \sum_i
    V(r_i)c_i^\dagger c_i,
    \label{eq:soft-haldane-hamiltonian}
\end{equation}
where $H_{\mathrm{Haldane}}$ is the Haldane Hamiltonian in Equation~\eqref{eq:haldane-hamiltonian}, restricted to the retained finite-flake geometry.

Unlike the hard-wall construction, the soft-confinement geometry contains two distinct boundaries: the physical outer edge of the finite flake and the internal confinement boundary near $r=R_{\mathrm{dot}}$. We distinguish these spatial regions by defining masks for the dot core, the internal boundary shell, and the outer edge. For an arbitrary region $\mathcal{R}$, we calculate
\begin{equation}
    P_{\mathcal{R}}^{(k)}
    =
    \sum_{i\in\mathcal{R}}
    \rho_i^{(k)}.
    \label{eq:region-participation}
\end{equation}
The resulting core, internal-boundary, and outer-edge participation values determine whether an eigenstate is concentrated in the center of the dot, near the soft-confinement wall, or near the physical termination of the full sample.

This configuration also introduces $V_0$ and $\xi$ as additional parameters. Varying $V_0$ tests how the spectrum and eigenstates evolve as the central region becomes increasingly isolated, while varying $\xi$ tests their sensitivity to the sharpness of the confining potential. The resulting $(V_0,\xi)$ phase diagram therefore probes not only changes in the energy spectrum, but also the redistribution of eigenstate weight among multiple spatial regions.

Together, these configurations broaden the Haldane phase-diagram workflow from a periodic bulk setting to finite geometries with physically meaningful boundaries: the hard-wall dot isolates a physical open boundary, while the soft-confinement dot introduces a tunable internal potential boundary inside a larger sample. Boundary conditions thus become substantive components of the simulation task, and a phase diagram can be assessed not only by bulk observables such as the spectral gap or ground-state energy, but also by whether low-energy eigenstates localize where expected.

\subsection{The Hubbard model on a honeycomb lattice}
\label{sec:hubbard-honeycomb}
Like the Haldane model, our version of the Hubbard model~\cite{hubbard} lives on a honeycomb lattice with two sublattices, $A$ and $B$. It has a hopping term $t$ similar to the Haldane model's $t_1$ but also has an onsite interaction term $U$. Unlike the spinless Haldane model discussed above, the Hubbard model describes spin-$\frac{1}{2}$ fermions, where each electron also has a spin $\sigma \in \{\uparrow, \downarrow\}$.  

The Hubbard Hamiltonian can be written as
\begin{equation}
    H = -t \sum_{\langle i,j\rangle,\sigma} \left( c_{i,\sigma}^{\dagger} c_{j,\sigma} + \text{h.c.} \right) + U \sum_i c_{i,\uparrow}^\dagger c_{i,\uparrow} c_{i,\downarrow}^\dagger c_{i,\downarrow},
\end{equation}
where $c_i^\dagger$ and $c_j$ are standard fermionic creation and destruction operators respectively, and $\text{h.c.}$ denotes the Hermitian conjugate of the hopping term.

\begin{figure}[!t]
\centering
\includegraphics[width=0.9\linewidth]{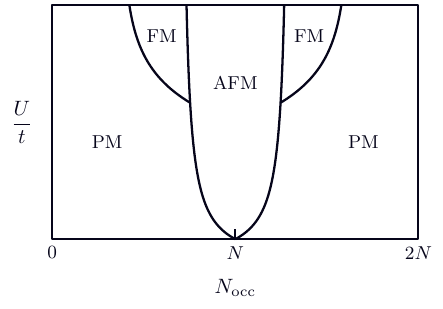}
\caption{Schematic magnetic phase diagram of the Hubbard model after Hirsch~\cite{hubbard_magnetic}, plotting $U/t$ against the occupation number $N_\text{occ}$, where $N_\text{occ} = N$ is half filling. The labels denote the antiferromagnetic (AFM), ferromagnetic (FM), and paramagnetic (PM) regions.}
\label{fig:hubbard-phase}
\end{figure}

The Hubbard model's magnetic phases are of particular research interest, as varying $U$, $t$, and $N_\text{occ}$ can change the ground state between being antiferromagnetic, ferromagnetic, and paramagnetic~\cite{hubbard_magnetic}, as sketched in Figure~\ref{fig:hubbard-phase}. On a finite cluster, the magnetization itself is not a useful order parameter, since the ground state of a spin-rotation-invariant Hamiltonian carries no net moment in any direction. The phases are instead identified by the spin structure factor, the two-point correlator $\langle \hat{\mathbf{S}}_s \cdot \hat{\mathbf{S}}_{s'} \rangle$ summed over every pair of sites, evaluated at the ordering pattern each phase selects: the staggered factor $S_\text{stag}$, which weights the two sublattices with opposite sign, and the uniform factor $S_\text{total}$ at $q = 0$, which weights them equally and so measures the total spin. Antiferromagnetic order shows up as an enhanced $S_\text{stag}$ while the opposing sublattice moments cancel in $S_\text{total}$; ferromagnetic order shows up as a large $S_\text{total}$ while $S_\text{stag}$ is suppressed; and in the paramagnetic phase neither is enhanced beyond what an uncorrelated state at the same filling already gives. Section~\ref{sec:hubbard-spin-structure} defines both factors precisely and measures them using \ours.

While the layout of sites in the Hubbard model is the same as in the Haldane model, just with the addition of spin, orbitals are filled in an alternative spin configuration referred to as the \textit{N\'eel} strategy~\cite{neel_2001,neel_dmrg,neel_hubbard}, instead of the \textit{packed} or Hartree-Fock initialization present for other models.

Additionally, the Hubbard Hamiltonian's interacting term means that the energy can no longer be obtained via a reduction to the single-particle Hamiltonian. The full many-body Hamiltonian, which is exponential in the number of sites and thus in the number of qubits for quantum simulation, must be used instead. This makes the Hubbard model particularly interesting for the possibility of demonstrating a quantum advantage.

\subsection{Overview of quantum simulation techniques}

\subsubsection{Variational quantum eigensolver}

The variational quantum eigensolver (VQE)~\cite{vqe_orig} aims to find the ground state energy $E_0$ given an arbitrary Hamiltonian $\hat{H}$. VQE works due to the fact that
\begin{equation}\label{eq:vqe}
    E_0 \leq \frac{\langle \Psi| \hat{H}|\Psi\rangle}{\langle \Psi | \Psi\rangle}
\end{equation}
for any wavefunction $|\Psi\rangle$. 

Translating this task to quantum simulation requires the expression as a series of unitary operations. Adopting the notation of~\cite{vqe}, we denote an arbitrary wavefunction $|\Psi\rangle = U(\boldsymbol{\theta}) |\boldsymbol{0}\rangle$, where $\boldsymbol{\theta} \in (-\pi, \pi]^p$ denotes a vector of $p$ parameters and $|\boldsymbol{0}\rangle = |0\rangle^{\otimes n}$, where $n$ is the number of qubits.

We thus have that
\begin{equation}
    E_\text{VQE} = \underset{\boldsymbol{\theta}}{\min} \langle\boldsymbol{0}|U^\dagger(\boldsymbol{\theta})\hat{H}U(\boldsymbol{\theta})|\boldsymbol{0}\rangle,
\end{equation}
where $E_\text{VQE} \geq E_0$ by Equation~\eqref{eq:vqe}, approaching $E_0$ as the ansatz becomes sufficiently expressive and the optimizer converges.

Whereas the general idea of VQE is simple, good simulation requires precise tuning of several parameters, all of which are configurable using \ours. We defer the discussion of the Hamiltonian construction itself to Section~\ref{sec:system-model-encodings}, and instead focus here on the choices involved in preparing it for VQE.

\paragraph{Qubit-space mapping.}

\ours targets fermionic Hamiltonians encoded in terms of creation and annihilation operators. It is necessary to translate these encodings into qubit space to simulate on a quantum computer; different protocols exist to facilitate this mapping into qubit space. The oldest of these is the Jordan-Wigner mapping~\cite{jordan-wigner}, which encodes the occupation of one spin orbital to the occupation of one qubit. That is, the number of qubits is equal to the number of spin orbitals: one per site for a spinless model, and two per site for a spin-$\frac{1}{2}$ model. To preserve generality and modularity, all qubit mappers supported by \ours exhibit this property.

\paragraph{Ansatz selection.} For every VQE execution, an \emph{ansatz}---a parameterized family of states $U(\boldsymbol{\theta})|\boldsymbol{0}\rangle$---must be chosen. It is expressed as a unitary operator in terms of $\boldsymbol{\theta}$ and defines the set of states over which the optimization is performed. In the context of quantum computation, the ansatz is expressed as a quantum circuit. For example, consider the \emph{excitation-preserving ansatz}~\cite{vqe_ansatz}, which is defined as a sequence of two-qubit gates on neighboring qubits,
\begin{equation}\label{eq:ep-ansatz}
    U_\text{EP}(\theta, \phi) = \begin{pmatrix}
        1 & 0 & 0 & 0 \\
        0 & \cos(\theta/2) & -i\sin(\theta/2) & 0 \\
        0 & -i\sin(\theta/2) & \cos(\theta/2) & 0 \\
        0 & 0 & 0 & e^{-i\phi}
    \end{pmatrix}
\end{equation}
where each gate has two parameters $\theta$ and $\phi$. The single-parameter $R_z$ gates are additionally applied before and after the application of the excitation-preserving gate defined in Equation~\eqref{eq:ep-ansatz}.

\paragraph{Optimization technique.} A classical optimizer is required to transition from one parameter configuration to the next. Optimization algorithms designed for high-dimensional, noisy objectives, such as simultaneous perturbation stochastic approximation (SPSA)~\cite{spsa}, estimate a gradient from only two measurements per step regardless of the parameter count, which makes them more robust to shot noise when VQE is used to simulate many-body systems.

It should be noted that each VQE iteration executes only the shallow ansatz circuit, so the quantum circuit depth on each iteration is particularly small, which may make it better suited for execution on NISQ-era hardware~\cite{nisq}.

\subsubsection{Iterative quantum phase estimation}

Quantum phase estimation~\cite{qpe} is a fundamental quantum algorithm which estimates the phase of an eigenvalue corresponding to a unitary operator. Let $U$ be a unitary operator and $|\psi\rangle$ be one of its eigenvectors. The corresponding eigenvalue has unit magnitude and can therefore be written as 
\begin{equation}
    U|\psi\rangle = e^{2\pi i\theta}|\psi\rangle,
\end{equation}
where $\theta \in [0,1)$ is the phase. Quantum phase estimation produces $\theta$ to a prescribed finite precision.

Iterative quantum phase estimation (IQPE)~\cite{iqpe} is a variation of traditional phase estimation with limits on the number of qubits. While the precision of traditional phase estimation is determined by the number of qubits, the precision of IQPE is determined by the number of iterations, facilitating simpler circuits at the expense of the necessity of iterative computation.

To simulate the Hamiltonian $\hat{H}$ using IQPE, a \emph{time evolution operator} $U(t)=e^{-i\hat{H}t}$ is applied, where $t$ is a simulation parameter. Trotterization~\cite{trotterization} then discretely simplifies the time evolution operator as a quantum circuit. For a Hamiltonian $\hat{H}=\sum_{j=1}^m H_j$, where $H_j$ are arbitrary operators, the second-order Trotter formula is
\begin{equation}
    e^{-iHt} \approx \left(\prod_{j=1}^m e^{-iH_jt/2}\right) \left(\prod_{j=m}^1 e^{-iH_jt/2}\right),
\label{eq:second-trotter}
\end{equation}
where each factor can be further decomposed into a quantum gate.

\begin{figure}[!t]
\centering
\includegraphics[width=0.9\linewidth]{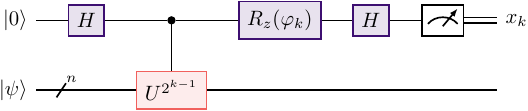}
\caption{The $k$-th iteration of the IQPE circuit, recovering the bit $x_k$ of the phase $\theta = 0.x_1 x_2 \cdots x_m$. Each iteration has a feedback rotation $R_z(\varphi_k)$, with $\varphi_k = -2\pi\,(0.0\,x_{k+1}x_{k+2}\cdots x_m)$.}
\label{fig:iqpe-circuit}
\end{figure}

A single ancilla qubit, prepared in $|0\rangle$ and placed in superposition by a Hadamard gate, controls the application of $U^{2^{k-1}}$ to the eigenstate register $|\psi\rangle$, where $U = U(t)$ is the Trotterized time evolution operator denoted in Equation~\eqref{eq:second-trotter}. The feedback rotation $R_z(\varphi_k)$, with $\varphi_k = -2\pi\,(0.0\,x_{k+1}x_{k+2}\cdots x_m)$, subtracts the phase contributed by the already-measured lower-order bits, resulting in the output bit $x_k$ of $\theta = 0.x_1x_2\cdots x_m$ after the application of a Hadamard gate. The $k$-th iteration of the IQPE circuit is depicted in Figure~\ref{fig:iqpe-circuit}.

Similarly to VQE, a handful of parameters dictate the execution of IQPE.

\paragraph{Time evolution parameter.} The selection of the time evolution parameter $t$ plays a major role in the accuracy of the IQPE execution. For the maximum eigenvalue of interest, denoted $E_\text{max}$, the choice of $t$ satisfies $E_\text{max}t < 2\pi$~\cite{hubbard_iqpe}. Since $\theta \in [0,1)$ maps to $E = -2\pi\theta/t$, this condition also keeps the recovered energies inside a single branch; violating it aliases an energy across the branch boundary. An appropriate $t$ value may be estimated from prior knowledge of a quantum system's energy scale, or determined empirically through preliminary executions over a range of $t$ values. Consequently, the optimal choice of $t$ is strongly model-dependent.

\paragraph{Number of Trotter steps.} In practice, rather than simulating the entire complex Hamiltonian for time $t$, we split the simulation into $N_\text{trot}$ distinct steps and simulate $\Delta t=t/N_\text{trot}$ as the time evolution parameter $N_\text{trot}$ times. Smaller steps substantially reduce the potential error in the simulation~\cite{trotter-error}, but increase the circuit depth, as each step contributes its own layer of gates.

\paragraph{Number of iterations.} The obtained phase $\theta=0.x_1x_2 \cdots x_m$ has a precision determined by the number of iterations $m$~\cite{hubbard_iqpe}. Similarly to the number of Trotter steps, increasing $m$ improves the phase resolution at the cost of additional computation. Unlike the number of Trotter steps, however, this trade-off is not in the circuit depth; instead, it increases the number of sequential quantum-circuit executions required to resolve the additional bits of the phase.

\subsection{Competitive classical algorithms}
Tensor-network approaches are widely used for many-body quantum simulation~\cite{Jaschke_2018}. By decomposing high-dimensional objects into low-rank approximations, tensor networks allow for a compacted representation of the quantum state~\cite{Schollwock2011DMRG,Or_s_2014,Verstraete01032008,Jaschke_2018}. 

The density matrix renormalization group (DMRG)~\cite{White1993DMRG} is one such tensor-network algorithm. Like VQE, DMRG is a variational algorithm: it determines the minimum-energy state within a restricted family of trial states. DMRG minimizes the expectation value by representing $|\psi\rangle$ as a matrix product state (MPS) with $\hat{H}$ as a matrix product operator (MPO)~\cite{Schollwock2011DMRG}. These are both decomposed into local tensors connected by internal bond indices. 

For a system of $N_s$ sites, the MPS takes the form
\begin{equation}
|\Psi\rangle
=
\sum_{{s_i}}
A_1^{s_1} A_2^{s_2} \cdots A_{N_s}^{s_{N_s}}
|s_1 s_2 \dots s_{N_s}\rangle,
\end{equation}
where $A_i^{s_i}$ are local tensors and $s_i$ labels the physical state at site $i$. The internal tensor dimensions, called \emph{bond dimensions}, constrain the entanglement the MPS can represent. Restricting these dimensions provides a compression that makes DMRG computationally efficient for suitable systems~\cite{Schollwock2011DMRG}. DMRG optimizes the MPS in sweeps by updating local tensor pairs while maintaining the remainder of the state fixed. At each step within a sweep, the two neighboring site tensors are optimized together as the remaining tensors are absorbed into the effective environment tensors. For an active two-site block, the tensors to the left and right of the block are contracted with the Hamiltonian to form the left and right environment tensors, $L^{[i]}$ and $R^{[i+1]}$ respectively. These environments take the contribution of the rest of the system and define the effective Hamiltonian
\begin{equation}
\hat{H}_{\mathrm{eff}}^{[i,i+1]}
=
L^{[i]} \cdot \hat{H}^{[i,i+1]} \cdot R^{[i+1]}.
\end{equation}

An iterative sparse eigensolver will then obtain its lowest-energy eigenvector and allow the optimized two-site tensor to be constructed for the current local update. Singular Value Decomposition (SVD) factors the optimized tensor and discards small singular values as needed to control the bond dimension. The sweeps are terminated when a convergence condition is satisfied, or a maximum number of sweeps is reached~\cite{Schollwock2011DMRG}.

Several notable parameters govern the trade-off between accuracy and computational resources in DMRG~\cite{Schollwock2011DMRG}.
\paragraph{Initial MPS.} The initial MPS provides a starting point for variational optimization and affects DMRG convergence time. Typically, product states or low-bond-dimension states consistent with the desired conserved quantum numbers are chosen. This selection is particularly important when several low-energy states are close in energy, since different initial states may favor convergence towards different low-energy solutions.
\paragraph{Maximum number of sweeps.} The number of sweeps determines the number of times the algorithm traverses the MPS during optimization. More sweeps provides additional opportunities for the variational state and corresponding energy to converge, but increases computational runtime.
\paragraph{Maximum bond dimension.} The maximum bond dimension specifies the largest virtual dimension permitted between neighboring tensors. In other words, it limits the number of singular values captured on each internal MPS bond. Larger values allow the MPS to represent states with greater entanglement and improve the energy estimate, but incur increased memory requirements and computation. 
\paragraph{Truncation cutoff.} During each SVD update, the truncation cutoff is the threshold below which singular values smaller than that threshold are discarded. A smaller cutoff retains more of the state and improves accuracy, while a larger cutoff produces a more aggressively compressed MPS with lower computational cost. In tandem with the maximum bond dimension parameter, this cutoff controls the size of the retained MPS.

\section{System Implementation}
\label{sec:system-implementation}
This section describes in detail the functionalities of the QuantumBenchPhase library. We cover all of \ours's execution method implementation pipelines: analytic computation, ideal and noisy simulation via VQE and IQPE, and classical benchmarking using DMRG.

\subsection{System design}

\ours is a modular library that uses advanced circuit pipelines for quantum and classical simulation. As such, we take care not to reinvent the wheel, and instead leverage preexisting specialized libraries for each of our execution modes. 

For classical matrix formulation, we use NumPy~\cite{numpy}, while for quantum circuitry, we use Qiskit~\cite{qiskit}, both of which are highly well-established and optimized Python libraries. 

For quantum error mitigation, we implement a modular mitigation-strategy architecture independent of any specific backend's built-in resilience options. Qiskit IBM Runtime's resilience options are effectively inert for local Aer-based simulation, which constitutes the majority of our noisy-simulation experiments, so relying on them would silently fail to
apply any mitigation at all. Each technique (M3 readout correction~\cite{mthree}, dynamical decoupling~\cite{DD}, and zero noise extrapolation~\cite{ZNE}) is instead implemented as a self-contained strategy exposing a small set of hooks (circuit transformation, measurement wrapping, and count correction) that any simulation method can opt into without modifying its core logic.

Qiskit~\cite{qiskit} contains a variety of adjacent libraries used throughout the \ours pipeline, including Qiskit Nature and Qiskit Algorithms. Qiskit Nature is used to represent fermionic Hamiltonians and transform them into circuits, while Qiskit Algorithms provides classical optimizer implementations employed by quantum simulation routines. The coalescence of these different tools allows users of \ours to use a simple simulation pipeline without needing to worry about engineering together tools from different libraries.

Building upon these libraries, \ours provides users an easy simulation configuration experience, requiring only the configuration of higher-level simulation parameters, while details of circuit construction and software integration are handled internally.

\subsubsection{The \ours pipeline}

\begin{figure}[!t]
\centering
\includegraphics[width=0.9\linewidth]{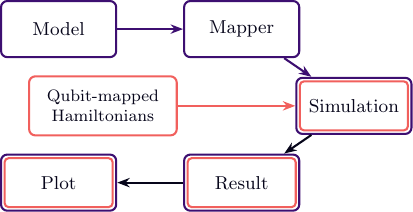}
\caption{The five-stage \ours pipeline. Built-in models flow through the model, mapper, simulation, result, and plot stages (purple), while pre-mapped HamLib or custom qubit-mapped Hamiltonians inject directly at the simulation stage (orange).}
\label{fig:pipeline}
\end{figure}

Our pipeline can be separated into five distinct stages, all of which are designed to be highly modular and configurable. The full \ours schematic is depicted in Figure~\ref{fig:pipeline}. We now briefly describe each step.

\paragraph{Model.}
\ours recognizes a custom lattice-aware model encoding structure based on YAML~\cite{yaml}. Users can choose to call one of the built-in physical models for a specific lattice, or create their own custom models by specifying the fermionic Hamiltonian terms and the general lattice and sublattice structure in a YAML file. Registering a custom model on \ours is both simple (often under 100 lines of YAML) and permanent (saved on the local disk).

\paragraph{Mapper.}
For analytic computation, this stage simply represents the materialization of the fermionic Hamiltonian matrix. Three general fermion-to-qubit mappings are supported to convert our model encodings into quantum circuits for VQE and IQPE: Jordan-Wigner~\cite{jordan-wigner}, Bravyi-Kitaev~\cite{bravyi-kitaev}, and Parity~\cite{parity}. We use the implementations defined in Qiskit Nature~\cite{qiskit}. For classical simulation using DMRG, \ours does not apply a fermion-to-qubit mapping. The fermionic operator representation is instead exported to the Julia backend, where it is reconstructed as an ITensor matrix-product operator for tensor-network optimization~\cite{Fishman_2022, tensorsnet-dmrg}.

\paragraph{Qubit-mapped Hamiltonians.}
The models described in the previous stage can utilize a variety of generic mappers. However, \ours provides the option to import qubit-mapped Hamiltonians from a tool such as HamLib~\cite{hamlib}, bypassing the mapper stage. This feature allows for more mapper flexibility, as certain model-specific mappings can optimize the Hamiltonian circuit representation, in turn improving simulation accuracy.

\paragraph{Simulation.}
This stage executes the specific simulation method, defined within the \ours library. We support analytic computation, VQE, IQPE, and DMRG. For execution using the qubit-mapped Hamiltonians of HamLib~\cite{hamlib}, this step is where that pipeline begins. Each simulation method has its own set of parameters which are set by the user.

\paragraph{Result.}
The simulation is executed across whatever parameter configuration the user chooses, rematerializing the specific Hamiltonian, mapping it, and running the simulation to get a full phase diagram. The full results are logged into a JSON file which the user can choose to save locally.

\paragraph{Plot.}
A plot is generated from experiment result logs. The visualization is accessible to the user in an interactive window and can be downloaded locally. We support 2D plots, 3D plots, and heatmaps depending on how many variables are scanned. The user can also generate error plots that show the difference between each pair of simulation methods, as well as analytic computation.

This modular structure easily allows for the future addition of more models, mappings, and simulation techniques, and allows full modularity in model parameters and the generation of highly variable phase diagrams.

\subsubsection{Client-level configuration}

\begin{figure}[!t]
\centering
\includegraphics[width=0.9\linewidth]{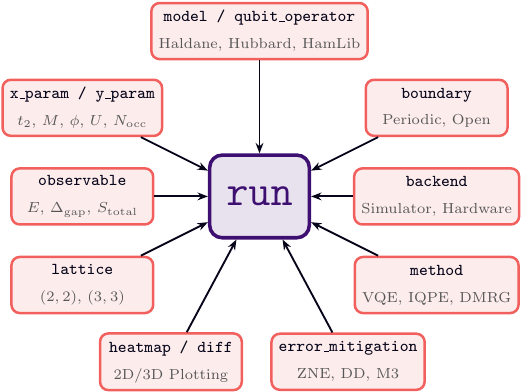}
\caption{The \texttt{run} command and examples of its configurable parameters, including the model and qubit-mapped pipeline inputs, simulation methods, lattice size, model parameters, observable, backend, and output paths.}
\label{fig:run}
\end{figure}

A challenge in developing any library is to create an intuitive and configurable API. For \ours, we chose to center the simulation around a single entry point, \texttt{run}, exposed both as a Python function and as a command-line command, to perform the library's primary task of generating a phase diagram. The \texttt{run} command is highly configurable, as illustrated in Figure~\ref{fig:run}, allowing the user to set parameters such as the model, the lattice size to simulate over, the simulation methods, method-specific simulation parameters, the noise model or hardware endpoint for quantum simulation, and the location path to save log and plot files.

A key benchmarking capability of \ours is the direct comparison of simulation methods under the same model and parameter configuration. Results from multiple methods can be plotted together in 2D or 3D, making differences between execution approaches immediately visible. Method-specific simulation parameters are supplied through configurable dictionaries rather than hard-coded into the pipeline which allows new simulation methods to be added independent of the rest of the library.

For larger parameter sweeps, \ours also supports multi-level parallel execution across phase-diagram workloads, with the associated scheduling, resource-management, and restart mechanisms described in Appendix~\ref{sec:parallelism}.

\subsection{Analytic computation}
\label{sec:analytic-computation}

Given a model, analytic computation materializes the Hamiltonian matrix corresponding to the model and diagonalizes it to get the relevant observables. This mode is intended to verify correctness of the Hamiltonian and resulting phase diagrams. For analytic computation, a user can invoke the \texttt{run} command with \texttt{Method.ANALYTIC}, where they can define the model parameters to scan over and their ranges as well as the observable to simulate.

\subsubsection{Model encodings}
\label{sec:system-model-encodings}

\begin{figure*}[!t]
\centering
\begin{subfigure}[b]{0.35\textwidth}
    \begin{lstlisting}[language=yaml,basicstyle=\ttfamily\scriptsize,frame=single]
spin: 1
n_dims: 2
lattice_shape: [Lx, Ly]
sites_per_cell: 2
terms:
  - kind: onsite
    sublattice: A
    coefficient: "+M"
  - kind: onsite
    sublattice: B
    coefficient: "-M"
  - kind: hopping
    from: A
    to: B
    offsets: [[0, 0], [-1, 0], [0, -1]]
    coefficient: "-t1"
    hermitian_partner: true
  - kind: hopping
    from: A
    to: A
    offsets: [[1, 0], [-1, 1], [0, -1]]
    coefficient: "-t2 * exp(1j*phi)"
    hermitian_partner: true
  - kind: hopping
    from: B
    to: B
    offsets: [[-1, 0], [1, -1], [0, 1]]
    coefficient: "-t2 * exp(1j*phi)"
    hermitian_partner: true
    \end{lstlisting}
\end{subfigure}
\hspace{0.01\textwidth}
 \begin{subfigure}[b]{0.55\textwidth}
     \centering
     \includegraphics[width=\linewidth]{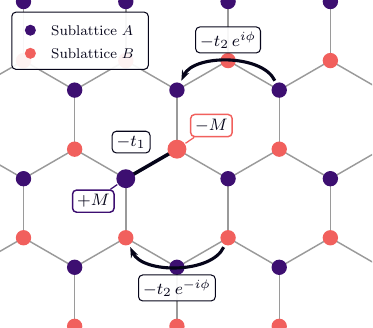}
 \end{subfigure}
\caption{The Haldane model's lattice-aware encoding in \ours. \emph{Left:} an excerpt of the YAML model file specifying the lattice geometry and Hamiltonian terms; \emph{right:} the resulting honeycomb lattice, with sublattices $A$ and $B$ and the highlighted $\pm M$ onsite, $-t_1$ nearest-neighbor, and $-t_2 e^{\pm i\phi}$ next-nearest-neighbor terms.}
\label{fig:haldane_yaml}
\end{figure*}

Each model, whether built-in or registered by the user, is encoded under the hood in YAML~\cite{yaml}, a language for structured data serialization. Consider Figure~\ref{fig:haldane_yaml}, which illustrates a piece of the Haldane model's YAML encoding defining its lattice structure along with a diagram showing how that encoding translates to the structure of its lattice. The \texttt{spin} field counts spin components per site, so \texttt{spin: 1} encodes the spinless Haldane model and \texttt{spin: 2} a spin-$\frac{1}{2}$ model such as Hubbard.

The core of a model's encoding comes in its terms. \ours supports three types of terms: onsite terms (energies on the same site), hopping terms (amplitudes for a particle to move between two sites), and density terms (interactions between particle densities, either on the same site or across a bond). These define the interactions of electrons on its different sublattices. For the case of the Haldane model, Figure~\ref{fig:haldane_yaml} depicts the YAML encoding of its Hamiltonian terms. The nearest-neighbor hopping term $-t_1$ has category ``hopping'' and travels from sublattice $A$ to sublattice $B$ and vice versa. On the other hand, for the next-nearest-neighbor parameter $-t_2 e^{i\nu_{ij}\phi}$, the sublattice being traveled from and to is the same, and a complex expression such as \texttt{-t2 * exp(1j*phi)} can be input to represent it. \ours uses Asteval~\cite{asteval} to parse these expressions. The chirality $\nu_{ij}$ is carried by the offsets rather than by the coefficient. The $B$ term lists the negated offsets of the $A$ term with the same coefficient, so a hop along a given lattice vector picks up $e^{+i\phi}$ on $A$ where it picks up $e^{-i\phi}$ on $B$. This relative sign is what breaks time-reversal symmetry.

\ours gives full control of the lattice structure to the models, so ``offsets'' are explicitly defined for each of the hopping terms as integer displacements in units of the lattice vectors. For the Haldane model, these are vectors that encode the cells the hoppings lead to relative to the cell an electron is currently on. For example, for the nearest-neighbor term, an electron on some $A$ site can either stay on its current cell---just change sublattices, giving offset $(0,0)$---hop one cell along $-\mathbf{a}_1$ to land on the $B$ site of that neighboring cell---giving offset $(-1, 0)$---or hop one cell along $-\mathbf{a}_2$ to land on the $B$ site of that neighboring cell---giving offset $(0,-1)$. This leads to a simple and modular structure for defining tight-binding models. 

The model encodings can easily be converted into Hamiltonian matrix form, where the size of the square matrix is just the number of spin orbitals, equal to the number of sites for a spinless model. For example, the onsite terms are present on the diagonal, while the nearest-neighbor hopping terms from $i$ to $j$ are present in row $i$, column $j$. 

\subsubsection{Diagonalization of the Hamiltonian matrix}

Once the Hamiltonian matrix $H$ is obtained, it is diagonalized to find the ground-state energy or other similar observables of interest. For non-interacting Hamiltonians, \ours computes the ground-state energy analytically as
\begin{equation}
    E = \sum_{i=1}^{N_\text{occ}} \lambda_i,
\end{equation}
where $\lambda_i$ are the eigenvalues of $H$ ordered as $\lambda_1 \leq \lambda_2 \leq \cdots \leq \lambda_{N_s}$ and the sum runs over the $N_\text{occ}$ lowest of them. For interacting Hamiltonians, such as the Hubbard model~\cite{hubbard}, we instead find the energy via diagonalization of the full many-body Hamiltonian matrix, which is of exponential size relative to the number of sites.

Open boundary conditions do not change the underlying eigenvalue problem, however, they do change the structure of the Hamiltonian matrix that must be diagonalized. Under periodic boundary conditions, translational symmetry permits a non-interacting lattice Hamiltonian to be decomposed into independent momentum-space blocks. As an example, in the Haldane model, each crystal momentum is associated with a small Bloch Hamiltonian acting on the two sublattice degrees of freedom. Open boundary conditions remove the wraparound hopping terms and break translational symmetry, so crystal momentum is no longer a good quantum number. The Hamiltonian must therefore be constructed and diagonalized directly in the real-space site basis.

For a finite, non-interacting system containing $N_s$ sites, the open-boundary Hamiltonian is an $N_s\times N_s$ Hermitian matrix. Its single-particle eigenvalue problem is
\begin{equation}
    H |\psi_k\rangle
    =
    \lambda_k |\psi_k\rangle,
\end{equation}
where $\lambda_k$ is the energy of the $k$th single-particle eigenstate. While the loss of translational symmetry removes the momentum-space block decomposition, the Hamiltonian remains quadratic and particle-number conserving. The many-body ground-state energy at fixed occupation number $N_{\mathrm{occ}}$ is therefore still obtained by filling the $N_{\mathrm{occ}}$ lowest single-particle eigenmodes:
\begin{equation}
    E_{N_{\mathrm{occ}}}
    =
    \sum_{k=1}^{N_{\mathrm{occ}}}
    \lambda_k.
\end{equation}
Thus, imposing open boundary conditions increases the numerical cost of the single-particle diagonalization but does not change its polynomial scaling or require construction of the exponentially large many-body Hamiltonian for a non-interacting model.

Open boundaries also modify the finite-system spectrum in physically meaningful ways. At fixed filling, the single-particle excitation gap may be defined as
\begin{equation}
    \Delta_{\mathrm{sp}}
    =
    \lambda_{N_{\mathrm{occ}}+1}
    -
    \lambda_{N_{\mathrm{occ}}}.
\end{equation}
Under periodic boundary conditions, this quantity primarily probes the bulk spectral gap. Under open boundary conditions, additional eigenvalues may appear inside the corresponding bulk gap because of finite-size or boundary-localized states. In a topological regime, these in-gap eigenstates can represent the finite-system manifestation of edge or interface modes. Consequently, the open-boundary gap can be considerably smaller than the periodic bulk gap even when the bulk remains insulating.

The associated eigenvectors provide observables beyond the eigenvalues alone. For eigenstate $|\psi_k\rangle$, the site-resolved density is
\begin{equation}
    \rho_i^{(k)}
    =
    \left|
        \langle i|\psi_k\rangle
    \right|^2.
\end{equation}
This permits the identification of states localized near a physical edge, a soft-confinement boundary, or an internal topological interface. In our Haldane model implementations, this distinction is used to analyze the hard-wall, soft-confinement, and topological-interface quantum-dot configurations. Diagonalization therefore provides not only the ground-state energy and spectral gap used to generate phase diagrams, but also the eigenstate information required to determine where low-energy states are spatially supported.

For interacting Hamiltonians, open boundary conditions similarly remove wraparound interaction and hopping terms and may eliminate translational symmetries that would otherwise be used to reduce the matrix into smaller blocks. They do not, however, change the exponential growth of the many-body Hilbert space. Exact diagonalization must still be performed on the relevant many-body Hamiltonian or conserved-particle-number sector, while approximate methods such as VQE, IQPE, or DMRG may be used for larger systems. In this setting, the choice of boundary condition becomes part of the benchmark: periodic systems test the reproduction of bulk behavior, whereas open systems additionally test finite-size spectra and boundary-sensitive observables.

\subsubsection{Derivation of the Bloch Hamiltonian}

\ours additionally supports the generation of phase diagrams plotting band structure in momentum space. To accomplish this, it takes in parameters defining the lattice vectors and sublattice positions. The number of sites per cell determines the size of the square Bloch Hamiltonian matrix $H(\mathbf{k})$ because the Fourier transform block-diagonalizes the full real-space Hamiltonian into one independent $n\times n$ block per crystal momentum, with $n$ the intra-cell orbital count. Since the Haldane model sits on a honeycomb lattice, the lattice vectors are $(-\sqrt{3}/2, -3/2)$ and $(\sqrt{3}/2, -3/2)$, while fixing a site in $A$ as the origin, the sublattice position for $B$ is $(0,-1)$. These vectors connect same-sublattice sites rather than nearest neighbors, because discrete translational symmetry acts on the Bravais lattice of unit cells~\cite{graphene-lattice}.

Given this geometry, \ours assembles $H(\mathbf{k})$ by iterating over the declared onsite and hopping terms and accumulating their contributions into the appropriate matrix entries. To produce the band structure, \ours scans the requested momentum axis over a discrete grid, constructs $H(\mathbf{k})$ at each grid point, and numerically diagonalizes it; the resulting $n$ eigenvalues are then plotted as the $n$ bands, and the corresponding eigenvectors are retained so that other observables can be evaluated on the same diagonalization.

\subsubsection{HamLib integration}

HamLib~\cite{hamlib} provides a vast library of qubit-mapped Hamiltonians for a wide range of problems intended to be used for benchmarking. \ours fully integrates with HamLib by supporting the use of a HamLib Hamiltonian in place of a selected model. Instead of performing a qubit mapping using a generic mapping technique, e.g., Jordan-Wigner~\cite{jordan-wigner}, the qubit-mapped Hamiltonian is loaded directly as a circuit to be computed using any of \ours's execution methods. This can be appealing in the case where a generic fermion-to-qubit mapping is undesirable, and a more specialized technique can be used for more precise simulation, or in the case where the Hamiltonian itself is more naturally described in terms of Pauli operators. We benchmark a selection of HamLib's provided Hamiltonians in Section~\ref{sec:evaluation-hamlib}.

\subsection{Quantum simulation}
\label{sec:quantum-simulation}

\ours supports quantum simulation via VQE and IQPE. To use them, a user can invoke the \texttt{run} command with \texttt{Method.VQE} and \texttt{Method.IQPE} respectively. When designing the library, our goal was to balance feasibility, accuracy, and modularity. These two simulation techniques were determined for their generality in applications and their many configurable points in an end-to-end execution.

For either simulation technique, the fermionic Hamiltonian is assembled as an object and then mapped using a circuit mapper. This stage is performed with Qiskit Nature~\cite{qiskit}, which has a built-in fermionic Hamiltonian object as well as a selection of fermion-to-qubit mappers that \ours directly calls down to. This produces the qubit operator representing the Hamiltonian, which the selected simulation method then consumes as part of its pipeline. Additionally, spinful models have the additional feature of selecting a N\'eel initialization strategy, as described in Section~\ref{sec:hubbard-honeycomb}. However, \ours defaults to a packed initial state as a fallback.

For both VQE and IQPE, the algorithms can be executed a configurable number of times on each run. For VQE, whose energies are variational upper bounds, we report the minimum across repetitions. IQPE is not variational, so for IQPE we report the median over the energies the repetitions decode to, which is robust to an occasional repetition that decodes to a spurious phase. For an observable other than the energy, we report the value measured in the repetition that reached the lowest energy. All hardware experiments in this paper use a single repetition. Runs are logged and output in a JSON file containing the full experiment parameters and results, and the user can choose to save it wherever they like by specifying a file path as a parameter.

A user can choose to plot any run as a 2D plot, 3D plot, or heatmap, depending on the parameters they specify to scan over for the phase diagram. The plots are generated using Matplotlib~\cite{matplotlib}, and similarly to logging, the user can simply input a file path to save the plot as a PDF.

\subsubsection{VQE pipeline}

The VQE pipeline begins with the selection of an ansatz. Specific ansatz constructions are effective for different use cases. By default, \ours uses the excitation-preserving ansatz, whose gates are defined in Equation~\eqref{eq:ep-ansatz}. This specific ansatz has been proven in prior literature~\cite{vqe_ansatz} to successfully preserve energy values for different fixed occupation numbers. The occupation number $N_\text{occ}$ is encoded by applying Pauli-$X$ gates to the first $N_\text{occ}$ qubits before applying the ansatz circuit itself. As this encoding identifies computational basis states with occupation numbers, it presumes the Jordan-Wigner mapping, and consequently every experiment reported in this paper uses it. This default applies to \ours models, whose particle number is conserved by construction. A qubit-operator run from HamLib carries no such guarantee---the transverse-field Ising Hamiltonian of Section~\ref{sec:evaluation-hamlib} has no particle-number symmetry---so those runs default instead to the hardware-efficient ansatz~\cite{hardware-efficient-ansatz} with no occupation prefix. Either default may be overridden. 

We chose not to use a construction such as the Slater determinant for the ansatz. While prior literature have done this in the context of interacting models such as the Hubbard model~\cite{vqe_ansatz}, it is model-specific and could be prohibitively expensive, inaccurate depending on how the Hamiltonian is set up, or not of interest depending on the specific model. In contrast, ansätze such as the excitation-preserving ansatz are general and have no model-specific information at the cost of simulation accuracy. That being said, the user can always override the default ansatz with their circuit of choice, such as a Slater determinant for the model they are investigating.

Once the ansatz is set up, optimization begins. If unconfigured, \ours defaults to the SPSA~\cite{spsa} optimizer, as its two-measurement gradient estimate maintains a robustness to shot noise as the parameter count grows suitable to simulating quantum many-body systems. We use the implementation provided by the Qiskit Algorithms~\cite{qiskit} library. That being said, a user can draw from other optimizers defined in that library, or define their own custom optimizer function. The user has full control over the number of VQE iterations before the algorithm terminates.

By default, the observable returned is ground-state energy. However, a user can also define model-specific observables to minimize. The optimizer minimizes the cost function, which is just $\langle H\rangle$, the expectation value of the Hamiltonian at the current state $|\psi(\boldsymbol{\theta})\rangle$, where $\boldsymbol{\theta}$ are the variational parameters determined by the ansatz. By Equation~\eqref{eq:vqe}, minimizing this value will converge at the ground-state energy. However, since the full parameters $\boldsymbol{\theta}$ are calculated, they can be used to find other observables as well. For some arbitrary observable $\hat{O}$, we can simply calculate $\langle \hat{O} \rangle = \langle \psi(\boldsymbol{\theta})|\hat{O}|\psi(\boldsymbol{\theta})\rangle$. This is the process we use to simulate the spin structure factors of the Hubbard model in Section~\ref{sec:hubbard-spin-structure}.

\subsubsection{IQPE pipeline}

The IQPE pipeline begins with the setup of the initial state. IQPE can be a highly expensive but highly rewarding simulation technique, in terms of accuracy, compared to VQE. To facilitate the choice of how much a user desires this trade-off, \ours allows the creation of a \emph{VQE-informed initial state}. This is the state produced by running VQE on the input for a small number of iterations. The idea is that VQE ``nudges'' the state in the right direction in terms of the optimization, before IQPE can take over and fine-tune the accuracy of the resulting energy. This technique has been shown to considerably improve the accuracy of IQPE in certain instances~\cite{iqpe-initial-state}.

The Hamiltonian is then Trotterized with $N_\text{trot}$ as the number of repetitions and $t$ as the time-evolution parameter. IQPE is then executed using a circuit construction built into \ours, exactly as shown in Figure~\ref{fig:iqpe-circuit}. A phase register is kept using the register functionality present in Qiskit~\cite{qiskit} to store the phase value as it is being added. The user has full control over the number of IQPE iterations.

Once IQPE is complete and the phase $\theta \in [0,1)$ is obtained, the ground-state energy is computed as $E_\text{IQPE} = -2\pi \theta / t$. Unlike VQE, IQPE does not keep track of a set of parameters that can be plugged into a circuit to produce a state, so it can only be used to compute the ground-state energy as opposed to any other observables.

\subsection{Noisy simulation}
\label{sec:noisy-simulation}

Real quantum devices, as well as noisy simulators \ours uses to
approximate them, do not execute circuits perfectly. \ours resolves its
backend into one of four regimes. If no backend is given, the circuit runs
on a noiseless \texttt{AerSimulator}~\cite{qiskit} and the run is treated as
ideal. Alternatively, a Qiskit \emph{fake backend} builds a local noisy
\texttt{AerSimulator} from a real device's calibrated noise model. The
remaining two possibilities are a real IBM device, executed via Qiskit
Runtime, and a real IQM
Resonance device~\cite{iqm_resonance, IQM_benchmark, practical-benchmarking}.

The noise present in the fake and real-hardware regimes falls into three
broad categories, each targeted by a different mitigation technique.
Gate error arises from imperfect implementation of single and two-qubit
gates, and accumulates with circuit depth, targeted by zero-noise
extrapolation~\cite{ZNE}. Decoherence, characterized by relaxation and dephasing
times $T_1$ and $T_2$, causes a qubit's state to degrade over time
regardless of whether it is actively being acted upon, including during
otherwise idle periods within a circuit; its dephasing component, to the
extent that it is driven by slow environmental drift, is targeted by
dynamical decoupling~\cite{DD}. Readout error occurs at the final measurement step, when a
qubit's true state is misreported as the opposite outcome, targeted by
matrix-free measurement mitigation (M3)~\cite{mthree}.

Zero-noise extrapolation~\cite{ZNE} amplifies a circuit's effective
gate error at several controlled scale factors, obtained by folding
the circuit ($C \rightarrow C(C^{-1}C)^n$ for odd scale factor $2n+1$),
which leaves the ideal, noiseless action of the circuit unchanged while
amplifying its physical noise. The resulting scale-dependent expectation
values are then extrapolated back to the zero-noise limit via a
least-squares linear fit.

Dynamical decoupling~\cite{DD} inserts a sequence of
refocusing pulses---\ours uses an XY4 sequence by default---into
otherwise idle qubit intervals identified by a transpiler-level
scheduling pass. This technique, adapted from spin-echo methods in
nuclear magnetic resonance, is effective against slowly drifting,
quasi-static noise that remains approximately constant over the
timescale of the refocusing sequence. It provides no benefit against
memoryless (Markovian) relaxation noise, since there is no persistent
noise process for the echo to reverse.

Matrix-free measurement mitigation~\cite{mthree} calibrates a
per-qubit confusion matrix characterizing the probability of a readout
bit flip, then inverts this matrix to correct the classical bitstring
distribution obtained from measurement, without requiring the full calibration matrix used by earlier
measurement-mitigation approaches. Because this correction operates on a
raw measurement distribution rather than a computed expectation value, it
attaches most directly to IQPE, whose iterative bit-decoding is itself built
from repeated single-qubit measurements. VQE's estimator exposes only
expectation values, so for VQE \ours instead substitutes a readout-corrected
estimator that applies the same M3 correction to the estimator's own raw
counts before the expectation value is formed, reusing its basis-rotation,
layout, and grouping logic.

\subsection{Classical benchmarking}
\label{sec:classical-benchmarking}
\ours incorporates DMRG through a Python-Julia bridge that integrates a tensor-network backend into the broader execution, logging, and plotting pipeline used by the quantum methods. The Python layer provides the fermionic Hamiltonian per set of parameters as described in the broader system, and details this information into an intermediate JSON representation containing model metadata including lattice dimensions, spin multiplicity, occupation number, model parameters, and fermionic operator terms.

The DMRG computation itself is performed by a bundled Julia script using ITensors and ITensorMPS~\cite{Fishman_2022}. The script parses the exported Hamiltonian and translates its fermionic creation and annihilation terms into an \texttt{OpSum} suitable for MPO construction. Sites enter the MPS in the model's native index order, running over unit cells with sublattice and spin as the fastest-varying indices; no reordering is applied, so for a two-dimensional lattice the MPS path is the row-major traversal of that indexing. Depending on whether the model is spinless or spinful, it initializes ITensor \texttt{Fermion} or \texttt{Electron} site indices, respectively. It then constructs an initial product MPS and invokes ITensor's native \texttt{dmrg} function call~\cite{Fishman_2022}.

The Python interface exposes the principal backend controls as method-specific parameters: the number of sweeps, a maximum bond-dimension sweep schedule, truncation cutoff, random seed, particle-number conservation, spin-$z$ conservation, and initial-state strategy. These settings are passed directly to the Julia backend through command-line arguments, allowing DMRG accuracy and resource use to be configured through the same \texttt{run} command used for VQE and IQPE.

\section{Experimental Evaluation}
\label{sec:experimental-evaluation}
In this section, we evaluate \ours on a wide suite of different physical models and Hamiltonians under all \ours execution modes. The large-scale classical and simulated quantum workloads were run on NERSC's Perlmutter supercomputer~\cite{perlmutter}, with computational strategy and execution setup detailed in Appendix~\ref{sec:parallelism}. The purpose of this section is to get a strong sense of the configurability of \ours and its applicability across distinct physical problems.

We separate our evaluation into three sections: (1) an evaluation over different phase diagrams of the Haldane model, (2) an evaluation over different phase diagrams of the Hubbard model, and (3) an evaluation over selected HamLib problems.

The experiments that follow cover various Hamiltonians across every execution mode \ours supports. The Haldane experiments recover a known topological phase boundary, contrast a periodic lattice against a hard-wall flake, and move from real-space fermionic circuits to a momentum-space Bloch Hamiltonian evaluated under device noise. The Hubbard phase diagrams move past the energy observable to magnetic structure factors and real-space site densities, then carry the same specification onto superconducting hardware with and without error mitigation. The HamLib phase diagrams are exhibited by a molecular electronic structure, a transverse-field Ising chain, and a combinatorial 3-SAT instance, confirming that externally defined Hamiltonians run through an identical interface. The Haldane $(M,\phi)$, Hubbard $(U,N_\text{occ})$, and 3-SAT $\alpha$ scans target a transition; the filling, bond-distance, and chain-length scans vary smoothly and instead test a method across a parameter range. 

We assess every experiment on the same criterion---whether the method quantitatively and qualitatively reproduces the shape of the exact surface---and quantify it by the absolute error of the observable between each algorithm and its analytic counterpart. The model, geometry, observable, simulation method(s), execution backend, and mitigation stack are independent parameters in one run configuration. These experiments demonstrate the versatility offered by \ours in performing a wide range of quantum benchmarking tasks and physical explorations.

\subsection{Phase diagrams of the Haldane model}

\subsubsection{Simulated ideal ground-state energy over $M$ and $\phi$}

The phase diagram depicted by Haldane~\cite{haldane} and shown in Figure~\ref{fig:haldane-phase} compares $M/t_2$ and $\phi$ to show sinusoidal phase boundaries based on the Chern number. Our task is to recover the shape of this landscape by simulating the ground-state energy of the Haldane model on a honeycomb lattice. On the $2\times2$ slice used here the energy varies smoothly rather than closing a gap, so what the run tests is whether each method reproduces the finite-size energy surface, whose sinusoidal structure tracks the analytic boundary.

Fixing $t_1=t_2=1$ at half filling, we execute VQE on a Qiskit Aer ideal simulator and DMRG classically and diagonalize the same Hamiltonian matrix analytically for reference. We use $10{,}000$ VQE iterations of a $5$-layer excitation-preserving ansatz and take the minimum over $10$ VQE repetitions; DMRG runs $4$ sweeps with bond dimensions up to $200$ and a cutoff of $10^{-9}$. We use a $2 \times 2$ parallelogram slice of a honeycomb lattice, representing $8$-qubit circuits to simulate, and vary $\phi$ over $[-\pi,\pi]$ and $M$ over $[-6,6]$.

\begin{figure}[!t]
    \centering
    \includegraphics[width=\columnwidth]{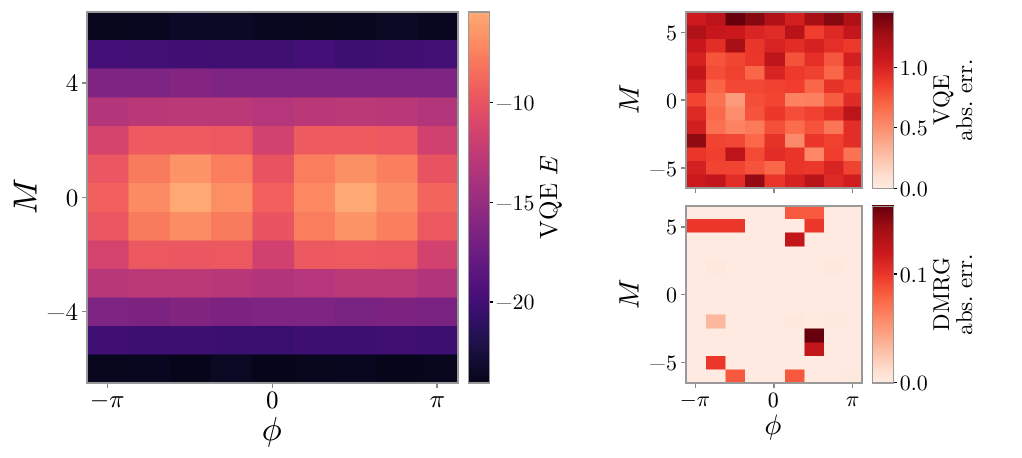}
    \caption{Ground-state energy of the Haldane model over flux and mass. The periodic $2\times2$ lattice is swept over the flux $\phi$ and the Semenoff mass $M$ at $t_1=t_2=1$ with \ours on an ideal Qiskit Aer simulator. The large panel is the VQE landscape and the smaller panels give the VQE and DMRG absolute error against exact diagonalization.}
    \label{fig:M_vs_phi}
\end{figure}

The results are shown in Figure~\ref{fig:M_vs_phi}. The VQE landscape traces the sinusoidal structure of the analytic surface, whose extrema sit at $M \approx \pm 5.20$ for $\phi = \pm\pi/2$, well inside the swept range of $M$. DMRG tracks the exact surface to a mean absolute error of $0.011$ against VQE's $0.90$; a $5$-layer excitation-preserving ansatz optimized to convergence still carries a variational gap that a converged DMRG sweep does not.

Recovering the shape of a known landscape from a quantum simulation, rather than from diagonalization alone, is the basic capability the rest of this section builds upon. The same parameter configuration can be used to directly compare the analytic reference, the quantum method(s), and the classical benchmark.

\subsubsection{Simulated ideal ground-state energy over $t_2$ and $N_{\text{occ}}$}

We now perform an experiment investigating how varying $t_2$ affects the shape of the ground-state energy plot over all possible occupation numbers. Similar experiments have been performed in prior work in the context of quantum benchmarking~\cite{hubbard_iqpe}.

While the periodic Haldane model provides a convenient benchmark through its translational symmetry and analytically understood bulk phase diagram, many physically relevant systems instead possess finite boundaries. Introducing a hard-wall boundary removes the translational symmetry that permits a momentum-space description, requiring the Hamiltonian to be constructed and solved directly in the real-space site basis. Although the model remains exactly solvable for tractable system sizes, the finite geometry introduces additional boundary-sensitive physics, including edge-localized states that coexist with the bulk spectrum. Consequently, reproducing both the bulk energy landscape and the emergence of finite-size boundary features presents a more demanding and physically representative benchmarking task than the periodic system alone.

To investigate this regime, we add a finite-flake geometry alongside the periodic lattice, retaining only lattice sites within a prescribed mask and omitting hopping terms that would otherwise extend beyond the physical boundary. This produces a hard-wall quantum-dot geometry while preserving the underlying Haldane Hamiltonian in the interior of the lattice. Running the same parameter configuration over $t_2$ and $N_{\mathrm{occ}}$ under both boundary conditions, \ours evaluates the resulting finite Hamiltonian across its supported simulation methods, enabling direct comparison of analytic diagonalization, VQE, IQPE, and DMRG in a setting where boundary effects become an explicit component of the benchmark.

We execute VQE and IQPE on a Qiskit Aer ideal simulator and DMRG classically. We use $10{,}000$ VQE iterations of a $5$-layer excitation-preserving ansatz over $10$ VQE repetitions; we use $8$ IQPE iterations with $t=0.2$ and $5$ Trotter steps, warm-started from a shallow VQE run, and take the median over $20$ IQPE repetitions. We use a $2 \times 2$ parallelogram slice of a honeycomb lattice, representing $8$-qubit circuits to simulate, and vary $N_{\mathrm{occ}}$ over $0$--$8$ and $t_2$ over $[0,1]$.

\begin{figure}[!t]
    \centering
    \includegraphics[width=\columnwidth]{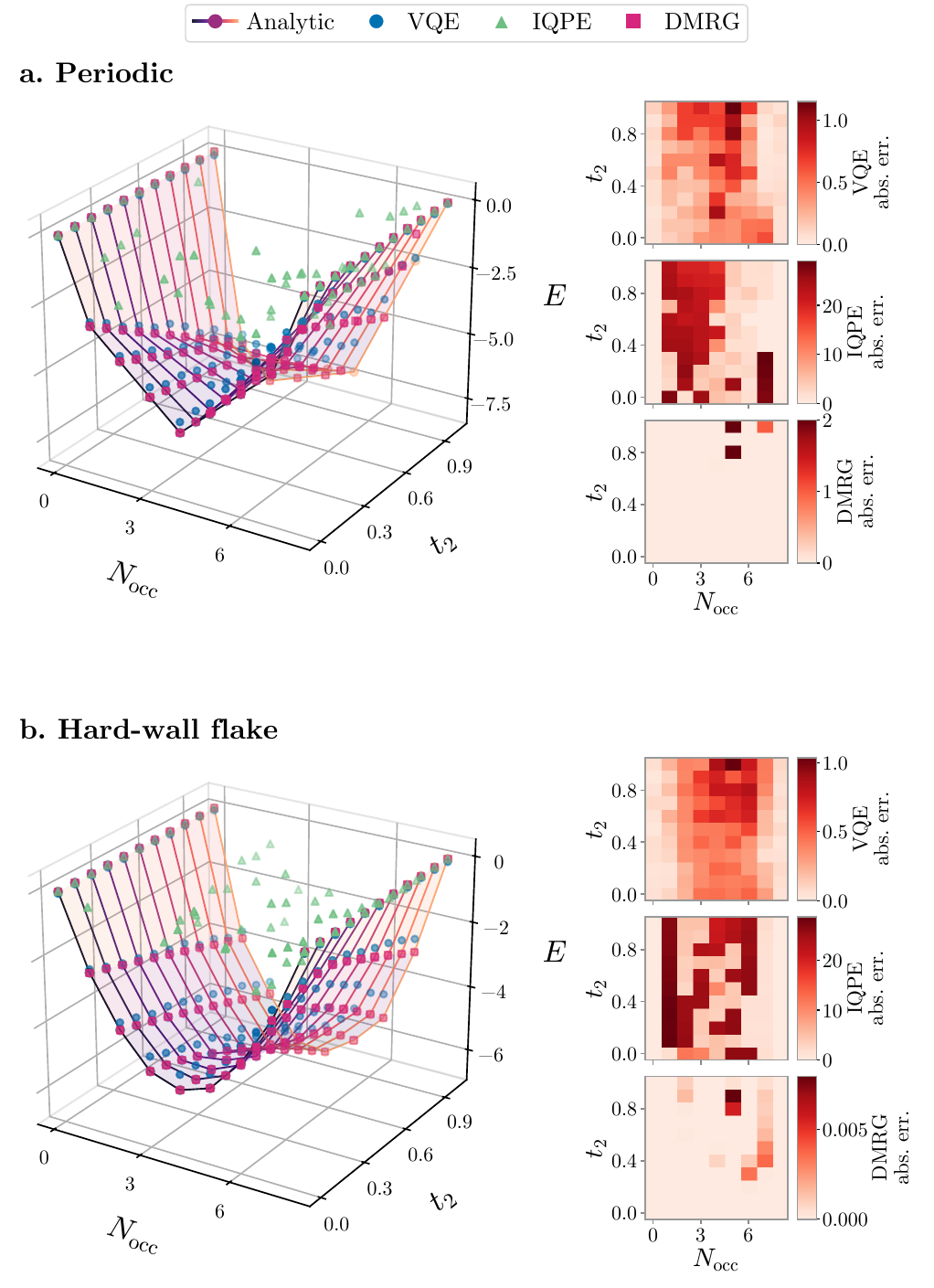}
    \caption{Ground-state energy of the Haldane model over filling and next-nearest-neighbor hopping. The $2\times2$ lattice is swept over $N_{\mathrm{occ}}$ and $t_2$ at $t_1=1$, $\phi=\pi/4$, $M=0$ on an ideal Qiskit Aer simulator, with row (a) periodic and row (b) a hard-wall flake. Each large panel overlays the VQE, IQPE, and DMRG estimates on the exact surface, and the smaller panels give each method's absolute error on its own color scale. One parameter specification drives both geometries, and the flake row adds edge-localized states inside the bulk gap that the periodic row cannot host.}
    \label{fig:ideal_nocc_vs_t2_haldane}
\end{figure}

The results are shown in Figure~\ref{fig:ideal_nocc_vs_t2_haldane}, whose two rows give the periodic lattice and the hard-wall flake respectively.

Both geometries exhibit the same broad dependence on filling. The ground-state energy is $0$ at $N_{\mathrm{occ}}=0$, becomes increasingly negative as the lowest-energy single particle modes are occupied, reaches its minimum near half filling, and returns to zero at $N_{\mathrm{occ}}=8$, where the complete single-particle spectrum is occupied. Increasing $t_2$ generally deepens the intermediate-filling minimum by increasing the contribution of next-nearest-neighbor hopping. The hard-wall surface is less negative than the periodic surface because removing the wraparound bonds reduces the connectivity of the lattice, while the boundary-sensitive eigenstates of the finite flake alter the detailed dependence on occupation number.

VQE tracks the exact surface in both geometries, with absolute errors below approximately one energy unit across the run. IQPE is substantially less uniform: although many cells remain close to the exact result, isolated estimates deviate by approximately $20$ energy units, demonstrating that a fixed time-evolution parameter, Trotter depth, and iteration count is not equally effective across all fillings and hopping strengths. DMRG is nearly exact for the hard-wall flake, with errors below approximately $5\times10^{-3}$, and for most of the periodic run, although a small number of periodic cells reach errors of order $2$, so its periodic maximum is far above its mean. We attribute these to the initial product state occasionally converging to a competing low-lying state rather than to bond-dimension truncation.

Ideal simulation gives a sense of the performance of quantum simulation algorithms without needing to consider the effects of error, which can make it useful to benchmark performance given certain simulation parameters, such as the ansatz, number of iterations, etc.

\subsubsection{Simulated noisy band structure over momentum space}
Our phase diagram experiments are primarily performed using real-space fermionic Hamiltonians. This domain is interesting in the context of benchmarking since the number of qubits scales with the number of sites. However, \ours also supports execution using Bloch Hamiltonians in \textit{momentum space}. We illustrate this workload by running a band-structure experiment. The Haldane Bloch Hamiltonian is $2\times2$ which is a single-qubit workload and functions as a smoke test of the momentum-space path rather than a demanding simulation; error mitigation is disabled here, as in every simulator experiment in this paper, and is exercised only on hardware in Sections~\ref{sec:hubbard-hardware} and~\ref{sec:evaluation-hamlib}.

We execute VQE and IQPE on a Qiskit Aer simulator carrying the FakeSherbrooke noise model and DMRG classically. We use $80$ VQE iterations of a $6$-layer ansatz in a single repetition; we use $8$ IQPE iterations with $t=0.2$ and $5$ Trotter steps, and take the median of $20$ IQPE repetitions. The two configurations are matched in cost, each taking approximately $97$ seconds of single-core time per momentum point, so the comparison below is at equal budget rather than at equal iteration count. We use a Bloch Hamiltonian simulated on a single qubit, varying $k_x$ and $k_y$ over the full Brillouin zone on a $17\times17$ grid.

\begin{figure}[!t]
    \centering
    \includegraphics[width=\columnwidth]{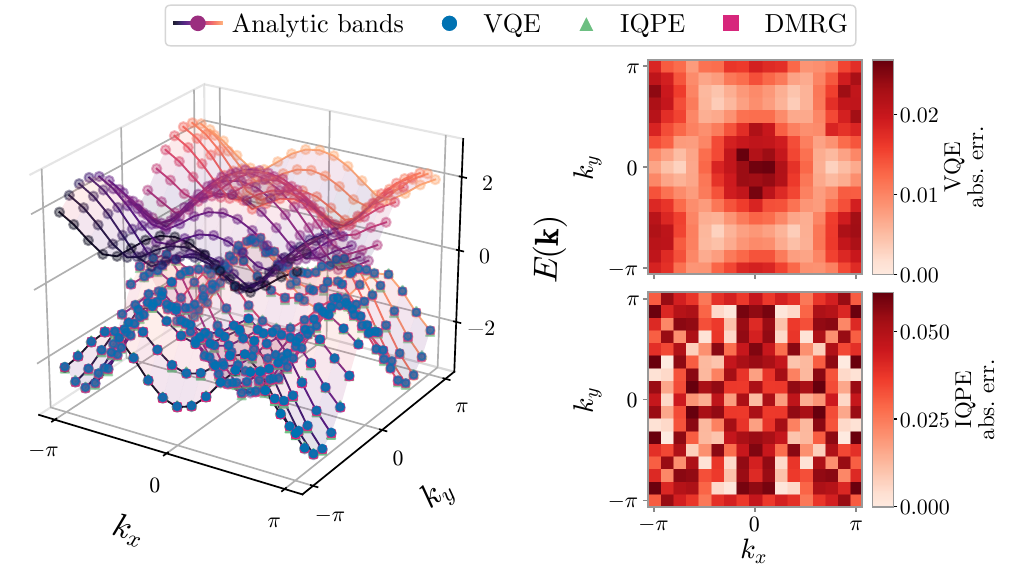}
    \caption{Band structure of the Haldane Bloch Hamiltonian over momentum space. The Brillouin zone is swept on a $17\times17$ grid at $t_1=1$, $t_2=0.1$, $\phi=\pi/4$, $M=0$ with \ours on the noisy FakeSherbrooke simulator using single-qubit circuits. The large panel overlays the VQE, IQPE, and DMRG estimates on both analytic bands, and the smaller panels give the VQE and IQPE absolute error against the lower band.}
    \label{fig:band-structure}
\end{figure}

The results are shown in Figure~\ref{fig:band-structure} where both quantum methods track the analytic lower band closely in absolute terms even under FakeSherbrooke's noise, though not equally well. VQE's absolute error against the lower band averages $0.013$ and peaks at $0.027$ across the Brillouin zone, while IQPE's averages $0.036$ and peaks at $0.061$, against a band that spans about three units of energy---$0.4\%$ and $1.1\%$ of the bandwidth respectively. DMRG, evaluated classically and therefore never exposed to the noisy backend at all, reproduces the band to machine precision, which confirms the reference is exact rather than demonstrating any noise resilience of its own.

We find that IQPE's error is the larger of the two at $85\%$ of the momentum points and $2.8\times$ larger on average. A plausible mechanism is that VQE's classical optimizer averages over many noisy measurements across its iterations, dampening the effect of any single corrupted execution, while IQPE's bit-by-bit classical feedback has no equivalent averaging: a bit misread early in the sequence propagates into every subsequent feedback rotation. The comparison shows that a method's relative accuracy is not fixed by the algorithm alone; it instead depends on the noise regime.

\subsection{Phase diagrams of the Hubbard model}

\subsubsection{Simulated ideal spin structure over $U$ and $N_\text{occ}$}
\label{sec:hubbard-spin-structure}
As a more interesting phase diagram, we examine the magnetic structure of the Hubbard model. The mean-field phase diagram calculated by Hirsch~\cite{hubbard_magnetic} and shown in Figure~\ref{fig:hubbard-phase} indicates that the Hubbard model can be in paramagnetic, ferromagnetic, and antiferromagnetic phases depending on the choice of $U$, $t$, and $N_\text{occ}$. That diagram is a mean-field square-lattice result in the thermodynamic limit, whereas we simulate a four-site honeycomb cluster exhibiting level crossings rather than true phases, so the comparison is qualitative: it tells us which magnetic orderings to look for and roughly where. Far from half filling the model exhibits a paramagnetic phase, while at half filling it exhibits an antiferromagnetic phase. At high $U/t$ and close to but not exactly at half filling, it exhibits a ferromagnetic phase. Our goal is to observe these phase boundaries by simulating the staggered and uniform spin structure factors.

We consider the local spin operator $\hat{\mathbf{S}}_s$ on each of the $N$ lattice sites $s$ (so the model carries $2N$ spin orbitals), and the sublattice sign term $\xi_s = \pm 1$, which is positive for sublattice $A$ and negative for sublattice $B$. Rather than the magnetization itself, we measure the two-point spin correlator summed over every pair of sites---the spin structure factor---at two ordering wavevectors. The staggered structure factor, which weights the two sublattices with opposite sign, is
\begin{equation}
    S_\text{stag} = \frac{4}{3 n_\text{eff}} \sum_{s,s'} \xi_s \xi_{s'} \langle \hat{\mathbf{S}}_s \cdot \hat{\mathbf{S}}_{s'}\rangle,
    \label{eq:s-stag}
\end{equation}
where $n_\text{eff} = \min(N_\text{occ},\, 2N - N_\text{occ})$ counts the singly occupied sites and the prefactor divides out the correlation an uncorrelated state carries for free. The reference here is an occupation-number product state, whose one-body density matrix is diagonal in the site basis: its inter-site spin correlations vanish, so only the $s = s'$ terms survive and each of those $n_\text{eff}$ singly occupied sites contributes $3/4$. Normalizing by that makes $S_\text{stag} = 1$ the paramagnetic reference at every filling and strips out a filling dependence that is not magnetic in origin. A general Slater determinant would not serve, since exchange gives it a nonzero connected correlator at $s \neq s'$. The uniform structure factor, at $q = 0$, collapses onto the square of the total spin operator,
\begin{equation}
    S_\text{total} = \sum_{s,s'} \langle \hat{\mathbf{S}}_s \cdot \hat{\mathbf{S}}_{s'}\rangle = \Big\langle \Big( \sum_s \hat{\mathbf{S}}_s \Big)^{\!2} \Big\rangle,
    \label{eq:s-total}
\end{equation}
which is the quantity the circuit estimates directly. For a spin eigenstate it equals $S(S+1)$, so it is quantized at $0$, $3/4$, $15/4$, and so on, and names the phase by which rung it sits on. We report it in this form rather than solving for $S$ itself, since that would invert an expectation value non-linearly, and the ansatz used below does not conserve total spin, leaving its state with no single $S$ to recover. Both sums carry the full Heisenberg dot product, so each contains the longitudinal $\hat{S}^z_s \hat{S}^z_{s'}$ term together with the transverse spin-flip terms.

The two observables separate the three phases because they respond to orthogonal patterns. In the paramagnetic phase, both sit at the value an uncorrelated state would give. In the antiferromagnetic phase, the two sublattices order oppositely, so $S_\text{stag}$ is large while the moments cancel in the uniform sum and $S_\text{total}$ stays at zero. In the ferromagnetic phase, every moment aligns, so $S_\text{total}$ is large while $S_\text{stag}$ is suppressed.

Both observables are expectation values in the ground state $|\psi\rangle$. Hence they can only be computed with a method that recovers the ground state itself, such as VQE or DMRG, and not with IQPE, which recovers only the ground-state energy.

We execute VQE on a Qiskit Aer ideal simulator. We use $400$ VQE iterations of a $4$-layer excitation-preserving ansatz optimized with L-BFGS-B, and take the repetition that reached the lowest variational energy out of $5$ VQE repetitions. We use a $2 \times 1$ parallelogram slice of a honeycomb lattice, giving $N = 4$ sites and, under the Jordan-Wigner mapping of $2N$ spin orbitals, $8$-qubit circuits, and we vary $U$ over $[0,80]$ so that the run covers the ferromagnetic transition. The ansatz is prefixed with a N\'eel product state---one electron per site with the spin alternating by sublattice---rather than by filling the lowest spin orbitals, which on the interleaved site-spin ordering would doubly occupy half the sites and place the optimizer at the highest-energy reference for a repulsive $U$. We plug the optimized parameters into the ansatz to get the ground state and use it to measure both structure factors. Since the ansatz conserves particle number but not total spin, its $S_\text{total}$ is not constrained to the quantized rungs above and varies smoothly across the run.

\begin{figure}[!t]
    \centering
    \includegraphics[width=\columnwidth]{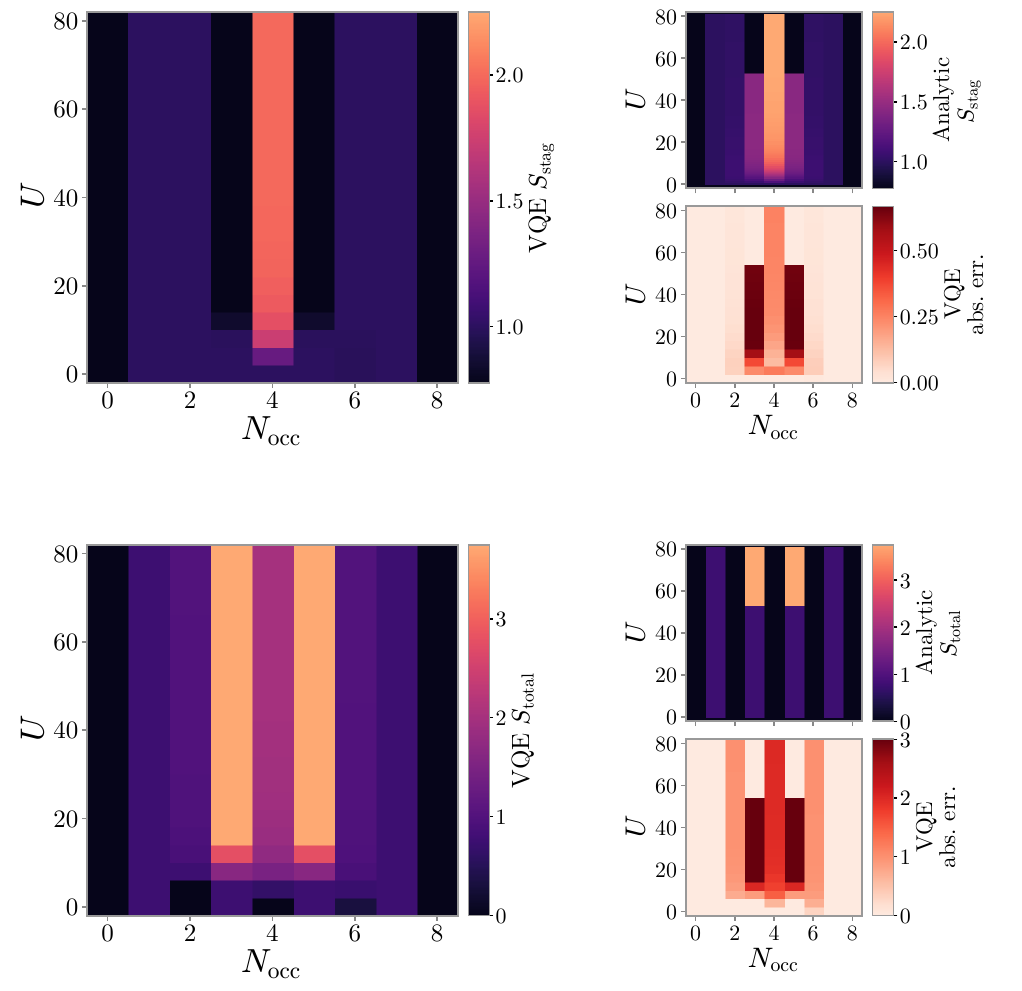}
    \caption{Spin structure factors of the Hubbard model over filling and repulsion. The periodic $2\times1$ lattice is swept over $N_{\mathrm{occ}}$ and $U$ at $t=1$ with VQE on an ideal Qiskit Aer simulator, giving the normalized staggered structure factor $S_{\text{stag}}$ on top and the uniform one $S_{\text{total}}$ below. Each large panel is the VQE result, with the smaller panels giving the exactly diagonalized reference on a shared color scale and the absolute error between them.}
    \label{fig:hubbard-mag}
\end{figure}

The results are shown in Figure~\ref{fig:hubbard-mag}. The exact reference resolves both phase boundaries. At half filling $S_\text{stag}$ rises monotonically from $1.00$ at $U=0$ to $2.25$, saturating by $U \approx 20$, which is the antiferromagnetic phase; the uniform channel is $S_\text{total}=0$ in that column at every $U$, as Lieb's theorem~\cite{lieb} requires for a balanced bipartite lattice. One electron away from half filling, at $N_\text{occ}=3$ and $5$, the ground state switches at $U_c = 53$ from $S_\text{total}=3/4$ to the fully polarized $S_\text{total}=15/4$, and $S_\text{stag}$ simultaneously drops to $0.778$. This $U_c$ is a finite-cluster level crossing, not a thermodynamic critical point, and the large $U/t$ at which it occurs is a finite-size artifact rather than a physically motivated coupling; what matters for benchmarking is that the exact reference places it definitely. The paramagnetic columns are flat at $S_\text{stag}=1$ throughout.

The VQE reproduces the antiferromagnetic phase closely and the ferromagnetic phase only in part. It tracks the half-filling rise to $S_\text{stag}=2.00$ against the exact $2.25$, recovering $80\%$ of the enhancement above the paramagnetic reference of $1.00$, and is exact at $N_\text{occ}=1$ and $7$ where the state carries no inter-site correlation to find. The whole run agrees with exact diagonalization to a mean absolute error of $0.147$ in $S_\text{stag}$, correlating at $+0.836$. The ferromagnetic transition, however, is misplaced. The VQE finds the ferromagnetic phase itself exactly, reaching the same $S_\text{stag}=0.778$ and the same saturated $S_\text{total}=15/4$ as the exact solution, but it enters that phase at $U \approx 16$ rather than $U_c = 53$, underestimating the critical repulsion by a factor of $3.3$. The cause is variational rather than numerical; the fully polarized state is a product state with no double occupancy, so it costs the ansatz nothing to represent and pays no $U$ penalty, whereas the correlated spin-$\tfrac{1}{2}$ state that is the true ground state below $U_c$ is much harder to build. The optimizer takes the cheaper state as soon as the two are close in energy. The same bias appears weakly at $N_\text{occ}=2$ and $6$, where $S_\text{total}$ drifts to $1.00$ against an exact $0$, and it is what drags $S_\text{stag}$ below unity in the $N_\text{occ}=3$ and $5$ columns well before the true transition. Both observables register the same effect, which is why the error panels concentrate on those two columns.

These results show the power of \ours to simulate and plot observables beyond the energy, using a method that recovers the ground state itself, such as VQE, to generate more complicated phase diagrams and to quantify where such a method departs from the exact answer.

\subsubsection{Analytical site density over real space on different boundary conditions}

While the Haldane model serves as the primary case study for introducing \ours's boundary-condition investigations, the hard-wall and soft-confinement constructions operate independently of the underlying tight-binding model, so identical boundary conditions apply to any lattice Hamiltonian \ours supports. To demonstrate this, we investigate the Hubbard model under both and compare the resulting real-space site-density distributions.

Rather than an energy-based observable, we analytically diagonalize each configuration and compute the site-resolved probability density of selected eigenstates, which reveals whether an eigenstate stays extended across the lattice or localizes near a physical edge or a confinement boundary. This is a complementary benchmark: it tests not the energy spectrum but whether a workflow reproduces physically meaningful localization.

\begin{figure}[!t]
    \centering
    \includegraphics[width=\columnwidth]{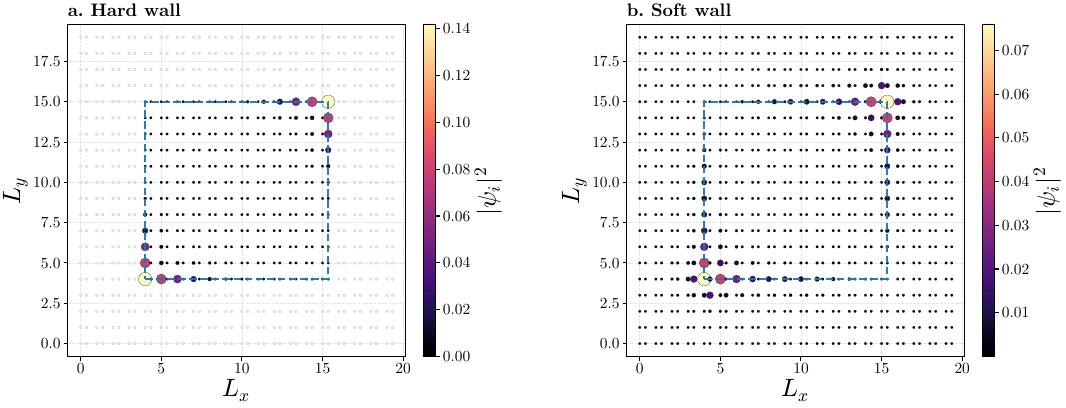}
    \caption{Site density of the Hubbard model under two boundary conditions. The density $|\psi_i|^2$ is summed over the eight dominant boundary-weighted eigenstates near zero energy on a $20 \times 20$ parent lattice with an induced $12 \times 12$ flake, computed with \ours by exact diagonalization. Panel (a) is a hard wall removing the outside sites, greyed out, and panel (b) is a soft confining potential of width $\xi=0.5$, each on its own color scale with the dashed outline marking the boundary. Deleting the sites pins the states on the flake edge at roughly twice the peak density of the soft confinement, whose finite interface width lets weight leak past the boundary.}
    \label{fig:hubbard-flake-density}
\end{figure}

The resulting density maps are shown in Figure~\ref{fig:hubbard-flake-density}, which contrasts the two boundaries on the same parent lattice. Boundary conditions substantially change the spatial structure of the eigenstates while the lattice and the simulation pipeline stay fixed, so \ours benchmarks the nontrivial spatial structure of quantum states alongside the usual spectral observables.

\subsubsection{Ground-state energy over $N_\text{occ}$ on quantum hardware}
\label{sec:hubbard-hardware}
Similarly to our simulation of the Haldane model's phase diagram over $t_2$ and $N_\text{occ}$, we perform a run over $N_\text{occ}$ for the Hubbard model, this time with a real superconducting hardware backend provided by IQM~\cite{IQM_benchmark}.

Fixing $t=1$ and $U=3$, we execute VQE on the IQM Garnet quantum computer, which has $20$ qubits in a square lattice architecture. We use a $2 \times 1$ parallelogram slice of a honeycomb lattice, representing $8$-qubit circuits to simulate. VQE uses a particle-number-preserving excitation-preserving ansatz with linear entanglement, prepared from the Hartree--Fock reference state with its variational parameters warm-started from the previous cell, optimized with SPSA over $5$ iterations, and takes a single repetition per cell. We run the identical scan twice: once with \ours's error-mitigation stack enabled---M3 readout mitigation, dynamical decoupling, and zero-noise extrapolation over noise factors $\{1,3\}$, a two-point extrapolation that fits its line exactly and so yields no residual with which to assess extrapolation error---and once with all three disabled, so that the two runs differ only in the mitigation applied. Every circuit is sampled at $4096$ shots, the shot count implied by the default precision of the estimator primitive \ours submits through. The eight-qubit Hamiltonian partitions into $3$ commuting Pauli groups, so each of the $9$ cells submits $15$ circuits across its $5$ optimizer iterations, giving $135$ circuits and $5.53 \times 10^5$ shots for the unmitigated run; zero-noise extrapolation doubles that circuit count and M3 adds two $20{,}000$-shot calibration circuits, bringing the mitigated run to $272$ circuits and $1.15 \times 10^6$ shots.

\begin{figure}[!t]
    \centering
    \includegraphics[width=\columnwidth]{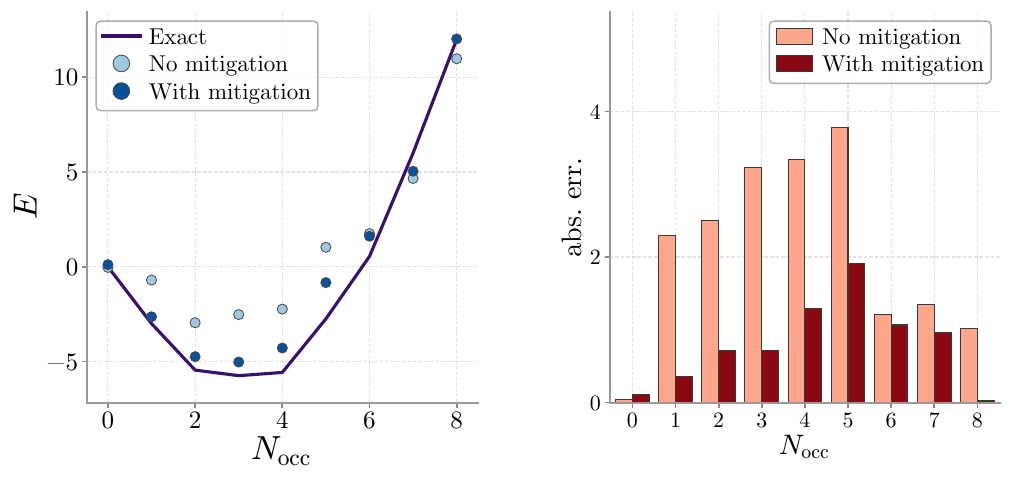}
    \caption{Ground-state energy of the Hubbard model on quantum hardware. The periodic $2\times1$ lattice is swept over $N_{\mathrm{occ}}$ at $t=1$ and $U=3$ with VQE on the IQM Garnet quantum computer, run once with \ours's full error-mitigation stack and once with it disabled. The left panel overlays both runs on the exactly diagonalized curve and the right panel gives each run's absolute error against it.}
    \label{fig:hubbard-hardware}
\end{figure}

The results are shown in Figure~\ref{fig:hubbard-hardware}. Both runs reproduce the shape of the exact curve, including the minimum near half filling and the steep interaction-dominated rise past $N_\text{occ}=6$, but they separate sharply in accuracy. Averaged over the scan, the mitigated run is off by $0.79$ in energy against $2.08$ for the unmitigated one, a factor of $2.6$; its worst cell, $1.91$ at $N_\text{occ}=5$, is still better than the unmitigated run's average. Both runs are near-exact at the two band edges $N_\text{occ}=0$ and $N_\text{occ}=8$, where the ground state is a single product state that the ansatz prepares without any variational work, and both degrade toward the interior of the scan, where the state is genuinely correlated and the circuits do the most work. The gap between them is widest over $N_\text{occ}=1$--$5$, exactly the region where entanglement is largest and the noise the mitigation stack targets accumulates fastest.

Running the same scan twice under a single configuration change is exactly the comparison \ours is built to make cheap: the model, lattice, ansatz, optimizer, and observable are all held fixed, and only the mitigation block of the run specification differs, so the gap between the two curves is attributable to mitigation alone. This allows a thorough investigation of error mitigation efficacy for specific problem Hamiltonians. 

\subsection{Phase diagrams of selected HamLib Hamiltonians}
\label{sec:evaluation-hamlib}

\subsubsection{Molecular hydrogen: Ground-state energy over molecule size and bond distance}

The molecular electronic structure Hamiltonian can be written as
\begin{equation}
    H = \sum_{pq} h_{pq} c_p^\dagger c_q + \frac{1}{2} \sum_{pqrs} h_{pqrs} c_p^\dagger c_q^\dagger c_rc_s,
\end{equation}
where
\begin{equation}
    h_{pq} = \int dx \, \phi_p^*(x) \left( -\frac{1}{2} \nabla^2 - \sum_A \frac{Z_A}{|\mathbf{r}-\mathbf{R}_A|} \right) \phi_q(x)
\end{equation}
is the one-electron integral for orbitals $p,q$ representing the electronic kinetic energy plus the attraction to each nucleus $A$ fixed at position $\mathbf{R}_A$, while
\begin{equation}
    h_{pqrs} = \int dx_1 \, dx_2 \, \frac{\phi_p^*(x_1)\,\phi_q^*(x_2)\,\phi_r(x_2)\,\phi_s(x_1)}{|\mathbf{r}_1-\mathbf{r}_2|}
\end{equation}
is the two-electron integral representing the Coulomb repulsion between two electrons where a pair occupying orbitals $(r,s)$ scatters into orbitals $(p,q)$. Our goal is to measure the energy over different hydrogen molecule sizes as well as the bond distance between atoms.

We analytically simulate the ground-state energy via materialization and diagonalization of the matrix corresponding to the qubit-mapped Hamiltonians defined by HamLib for different hydrogen molecule configurations. We vary molecule size over the linear chains $\mathrm{H}_2$, $\mathrm{H}_4$, $\mathrm{H}_6$, and $\mathrm{H}_8$ in the STO-6G basis, which under the Jordan--Wigner mapping give $n_\mathrm{qubits} \in \{4, 8, 12, 16\}$ at two spin orbitals per atom, and bond distance over $R \in \{0.5, 0.6, 0.7, 0.8, 0.9, 1.0\}\,\text{\AA}$. Alongside the exact reference we run DMRG classically on the same $24$ Hamiltonians, taking $24$ sweeps with the bond dimension ramped from $32$ to $256$, a truncation cutoff of $10^{-13}$, and a noise term annealed from $10^{-5}$ to $10^{-10}$ over the first six sweeps.

\begin{figure}[!t]
    \centering
    \includegraphics[width=\columnwidth]{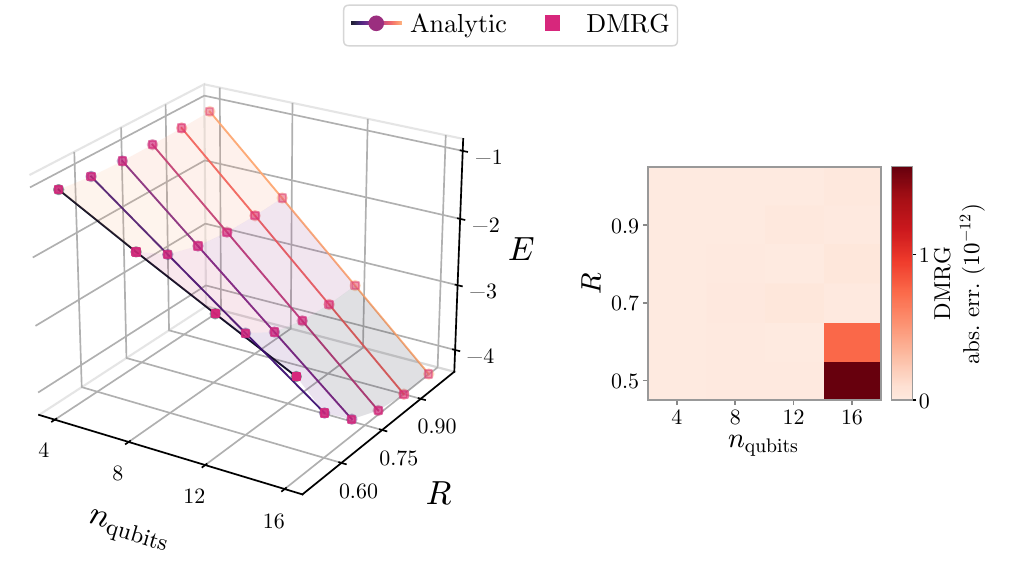}
    \caption{Ground-state energy of linear hydrogen chains over molecule size and bond distance. The HamLib STO-6G Hamiltonians for $\mathrm{H}_2$ through $\mathrm{H}_8$ under the Jordan--Wigner mapping are swept over $n_{\mathrm{qubits}}$ and the interatomic distance $R$, given in \text{\AA}, with energies in Hartree. The large panel overlays the DMRG estimate on the exactly diagonalized surface and the right panel gives DMRG's absolute error against it, in units of $10^{-12}$.}
    \label{fig:hydrogen}
\end{figure}

The results are shown in Figure~\ref{fig:hydrogen}. The exact surface is extensive in molecule size: at fixed bond distance the energy falls almost linearly in the number of atoms, deviating from a linear fit by at most $2.5\times10^{-3}$ for every $R \geq 0.6\,\text{\AA}$, since each additional atom contributes its own one- and two-electron integrals to the sum. Along the bond-distance axis each chain shows the expected binding minimum, but its position moves with size: $\mathrm{H}_2$ minimizes at $R = 0.7\,\text{\AA}$ while $\mathrm{H}_4$ through $\mathrm{H}_8$ all minimize at $R = 0.9\,\text{\AA}$, and the well flattens as the chain grows, falling from $3.6\times10^{-2}$ between the minimum and $R = 1.0\,\text{\AA}$ for $\mathrm{H}_2$ to $5.8\times10^{-3}$ for $\mathrm{H}_8$. The energy per atom at each chain's minimum rises from $-0.5725$ for $\mathrm{H}_2$ to $-0.5490$, $-0.5446$, and $-0.5427$ for $\mathrm{H}_4$, $\mathrm{H}_6$, and $\mathrm{H}_8$, converging toward the extended-chain value as the fraction of atoms sitting at a chain end shrinks: the closed-shell $\mathrm{H}_2$ bond is the most strongly bound configuration on the grid on a per-atom basis. Compression is where the size axis matters most. At $R = 0.5\,\text{\AA}$ the penalty relative to a chain's own minimum grows from $8.0\times10^{-2}$ for $\mathrm{H}_2$ to $1.50$ for $\mathrm{H}_8$, because nuclear repulsion accumulates over every pair in the chain while the compensating electronic binding does not. DMRG reproduces the exact surface over the entire grid to a maximum absolute error of $1.6\times10^{-12}$ and a mean of $1.1\times10^{-13}$; note the $10^{-12}$ scale on the error panel.

Varying molecule size and bond distance together is what separates these two effects. A single-molecule calculation at fixed $R$ recovers a binding curve, and a single chain length recovers a size trend, but only the joint scan shows that the two interact. The minimum shifts and the well flattens as atoms are added, and the compression penalty is a function of size rather than a fixed offset. \ours obtains this from HamLib Hamiltonians, with the exact reference produced by the same scan that produced the DMRG estimate.

\subsubsection{Transverse-field Ising model: Simulated ideal ground-state energy over chain length and field strength}

We evaluate the transverse-field Ising model (TFIM), a simple condensed matter model, over a one-dimensional chain with both PBCs and OBCs. Its Hamiltonian is defined as
\begin{equation}
    H = h \sum_i X_i + \sum_{\langle i,j\rangle} Z_iZ_j,
\end{equation}
where $h$ is the field strength and $\langle i,j\rangle$ runs over neighboring sites of the chain. Our goal is to simulate the ground-state energy over different chain lengths and varying field strength.

We execute VQE on a Qiskit Aer ideal simulator and DMRG classically. We use $10{,}000$ VQE iterations of a $5$-layer hardware-efficient ansatz~\cite{hardware-efficient-ansatz}, taking the minimum over $10$ VQE repetitions. This is the qubit-operator default rather than the excitation-preserving ansatz used for the lattice models above, since the TFIM conserves no particle number and a Hamming-weight-preserving ansatz could not represent its large-$h$ ground state. We vary chain lengths $L_x \in [4,12]$ in increments of $2$ and field strengths $h \in \{0, 0.5, 1, 2, 3, 4, 5, 6\}$, drawing from the TFIM Hamiltonians defined by HamLib for the chain configuration we are simulating.

\begin{figure}[!t]
    \centering
    \includegraphics[width=\columnwidth]{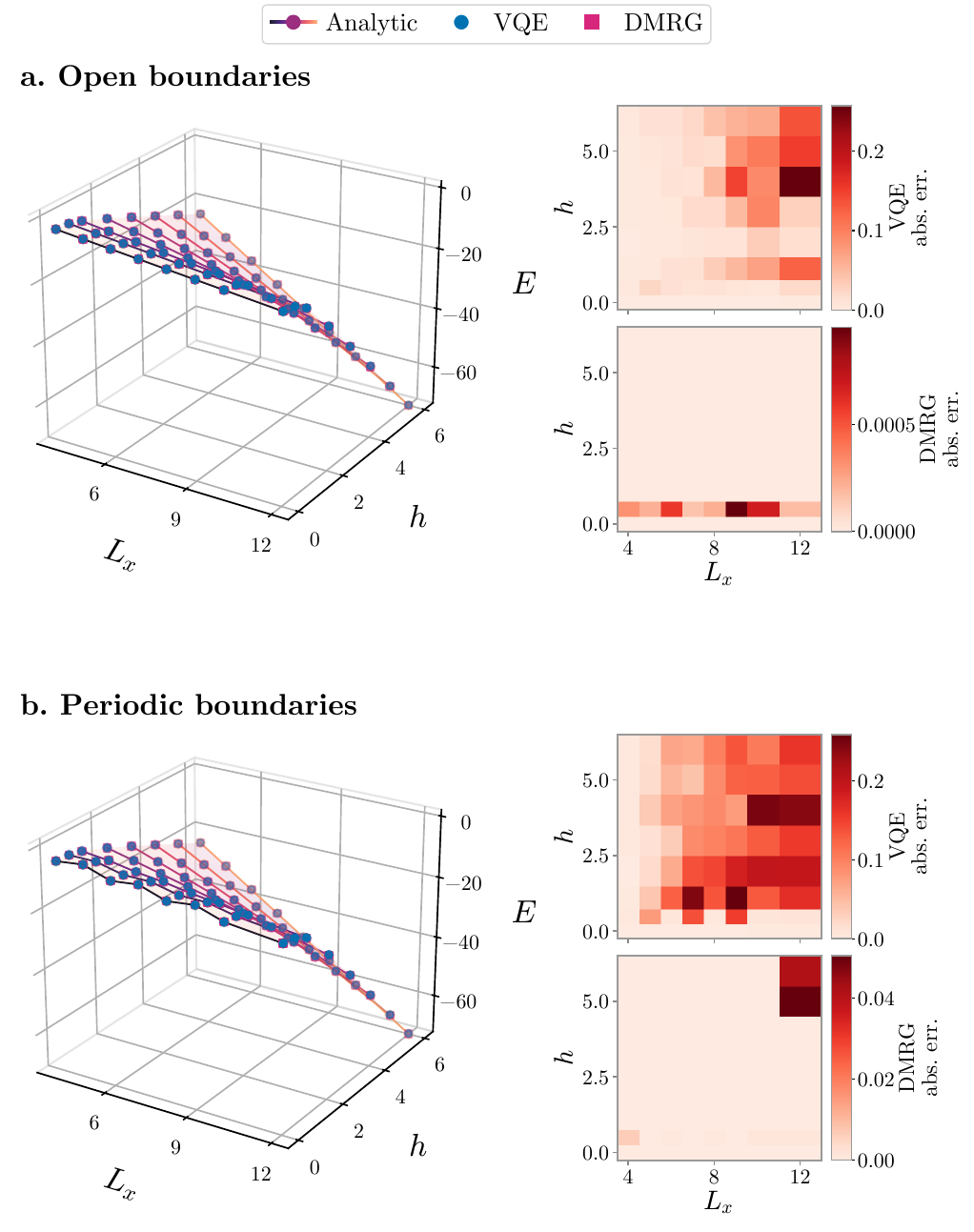}
    \caption{Ground-state energy of the transverse-field Ising chain over length and field strength. The one-dimensional HamLib chain is swept over $L_x$ and $h$ with VQE and DMRG on an ideal Qiskit Aer simulator, with row (a) left open and row (b) closed into a ring. Each large panel overlays both estimates on the exact surface, and the smaller panels give each method's absolute error on its own color scale. Closing the ring alters only the two end bonds, so the difference between the rows isolates how much of each method's error is a finite-size boundary effect rather than a function of chain length.}
    \label{fig:tfim}
\end{figure}

The results are shown in Figure~\ref{fig:tfim}, whose two rows give the open and periodic chains respectively. The exact surfaces display the expected extensive scaling of the TFIM ground-state energy. At fixed field strength, the energy becomes increasingly negative as $L_x$ grows because additional spins introduce further field and nearest-neighbor interaction terms. At fixed $L_x$, increasing $h$ also lowers the energy as the transverse field contribution becomes dominant. The open and periodic surfaces remain close because their Hamiltonians differ only through the boundary coupling. At weak field, the positive $Z_iZ_j$ interaction favors alternating spin configurations. Every chain length in this scan is even, so closing the ring frustrates no bond and the periodic chain simply gains one more satisfied bond than the open one; an odd-length ring, which this scan does not include, would instead frustrate one bond.

VQE reproduces the global energy landscape under both boundary conditions, with absolute errors below approximately $0.25$, but its accuracy depends on variables like chain length, field strength, and geometry. The periodic chain displays a broader region of elevated VQE error than the open chain, showing that the additional wraparound interaction changes the difficulty of the variational approximation. DMRG is effectively exact for the open chain, with errors below approximately $5\times10^{-4}$, and remains highly accurate for the periodic chain except at the longest chain length and strongest fields, where the error increases to approximately $4\times10^{-2}$. This contrast is consistent with the natural suitability of matrix product states for open one-dimensional systems and the additional nonlocal coupling introduced in the MPS ordering when the chain is closed into a ring.

Taken together, these runs demonstrate that \ours can use HamLib Hamiltonians to benchmark a simulation method simultaneously across a physical parameter, system size, boundary condition, and other parameters instead of a single problem instance. Both VQE and DMRG recover the qualitative TFIM energy surface, but the phase-diagram representation exposes structured regions in which their quantitative accuracy changes. In particular, VQE's finite-depth ansatz produces parameter-dependent errors that would not be visible from a single value of $L_x$ or $h$, while DMRG provides a near-exact classical reference whose remaining error is also sensitive to whether the chain is open or periodic. Treating the boundary condition as an independent configuration variable therefore allows \ours to separate general size scaling from geometry-dependent algorithmic difficulty.

\subsubsection{3-SAT: Minimum violated clauses over ratio on quantum hardware}

3-SAT is the problem of deciding whether some 3-CNF, i.e., a conjunction of clauses of the form
\begin{equation}
\begin{split}
    &(\lnot)^{s_i} x_i \lor (\lnot)^{s_j} x_j \lor (\lnot)^{s_k} x_k = \\ &I - \frac{1}{8} \left[ I + (-1)^{s_i} Z_i\right] \left[ I + (-1)^{s_j} Z_j\right] \left[ I + (-1)^{s_k} Z_k\right]
\end{split}
\end{equation}
where $s_{i,j,k} \in \{0,1\}$, is satisfiable via some selection for each $x$ bit. Our goal is to simulate the ``hardness'' of satisfying a 3-CNF over varying clause-to-variable ratios $\alpha$, the number of clauses per variable.

The observable we vary is the \emph{minimum number of violated clauses}, $n_\mathrm{viol}$: the number of clauses that the best possible assignment still fails to satisfy. It follows directly from the Hamiltonian above. Each clause contributes a term that is $1$ on the assignments satisfying it and $0$ on the one assignment that does not, so the Hamiltonian's largest eigenvalue is the number of clauses the best assignment satisfies. An $n$-variable instance at ratio $\alpha$ has exactly $\alpha n$ clauses, so
\begin{equation}
    n_\mathrm{viol} = \alpha n - \lambda_{\max}(H),
    \label{eq:n-viol}
\end{equation}
an exact rewrite of the measured eigenvalue rather than a separate quantity to simulate. It reads directly as satisfiability: $n_\mathrm{viol} = 0$ exactly when the instance is satisfiable, and its value otherwise is the number of constraints that must be given up. Raising $\alpha$ adds clauses without adding variables, so past some threshold the instance stops being satisfiable and $n_\mathrm{viol}$ climbs away from zero.

We execute VQE on IQM Garnet~\cite{IQM_benchmark}. We fix $n=4$ variables and instance index $5$ and vary the clause-to-variable ratio $\alpha$ over $\{2,3,4,5\}$, drawing the corresponding random 3-SAT instances from HamLib. VQE uses a RealAmplitudes ansatz of $2$ layers with linear entanglement, optimized with COBYLA over $50$ iterations, and takes a single repetition per cell; because the cost Hamiltonian counts satisfied clauses, the run targets its largest rather than its smallest eigenvalue, which we then convert to $n_\mathrm{viol}$. As with the Hubbard run above, we run the scan twice, with and without the M3, dynamical-decoupling, and zero-noise-extrapolation stack. Each circuit is again sampled at $4096$ shots. The diagonal cost Hamiltonian forms a single commuting group, so each of the $4$ cells submits one circuit per COBYLA iteration---$50$ circuits per cell, or $200$ circuits and $8.19 \times 10^5$ shots unmitigated---which the mitigation stack raises to $402$ circuits and $1.68 \times 10^6$ shots. These circuits are far shallower than the Hubbard ones---$21$ ISA layers and $6$ CZ gates apiece---but the larger iteration budget makes the execution cost comparable.

\begin{figure}[!t]
    \centering
    \includegraphics[width=\columnwidth]{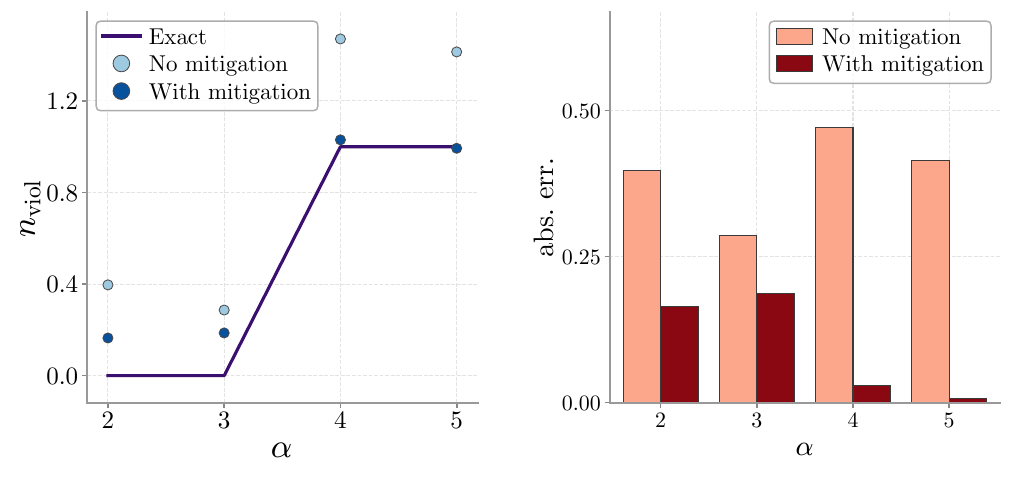}
    \caption{Minimum violated clauses of random 3-SAT instances on quantum hardware. Four-variable HamLib instances are swept over the clause-to-variable ratio $\alpha$ at a fixed instance index with VQE on IQM Garnet, once fully mitigated and once unmitigated, converting the cost Hamiltonian's largest eigenvalue to $n_\mathrm{viol}$ by Equation~\eqref{eq:n-viol}.}
    \label{fig:max3sat-hardware}
\end{figure}

The results are shown in Figure~\ref{fig:max3sat-hardware}. The sampled instances are satisfiable at $\alpha=2$ and $\alpha=3$, so $n_\mathrm{viol}=0$ there, and leave one clause unsatisfiable from $\alpha=4$ on, which is where these instances cross out of satisfiability. This crossing is a property of the instances sampled, not of the ensemble threshold $\alpha_c \approx 4.27$, which is defined in the large-$n$ limit and would require averaging many instances per $\alpha$ on a finer grid. Both hardware runs recover that step---these are $4$-qubit circuits, half the width of the Hubbard run, and the diagonal cost Hamiltonian needs no basis-change layers before measurement---and both stay well under half a clause of error throughout. The mitigated run misses by $0.10$ clauses on average, and by $0.03$ or less on the two unsatisfiable instances, against $0.39$ for the unmitigated run, a factor of $4.0$. Rounding either run to the nearest integer recovers the exact $n_\mathrm{viol}$ at every $\alpha$, so neither run misstates the satisfiability of an instance.

Taken together with Figure~\ref{fig:hubbard-hardware}, the two scans separate two things that error mitigation does. Mitigation helps by a similar order in both---a factor of $4.0$ here against $2.6$ on the Hubbard run---but what differs is whether the residual error is small enough to matter. Here, it leaves a discrete verdict intact, whereas on the wider, deeper Hubbard circuits even the mitigated run carries errors of order one in energy. Being able to make that comparison at all rests on \ours supporting combinatorial-optimization Hamiltonians from HamLib on hardware through the same interface as its lattice models. This facilitates broad comparison of simulation performance across different problem types.

\section{Related Work}

\paragraph{Hamiltonian simulation.}
Hamiltonian simulation is one of the applications of most interest for quantum computers, with the idea of using Trotterization~\cite{trotterization} dating back decades~\cite{hamiltonian-simulation}. While many decomposition techniques have been explored since~\cite{lcu, signal-processing, qubitization}, standard Trotterization remains surprisingly competitive with more recent approaches~\cite{trotter-error}. Beyond advances in Hamiltonian-simulation algorithms, considerable attention has also been devoted to the role of boundary conditions in condensed-matter and quantum-simulation studies~\cite{hatsugai1993chern,wimmer2010robustness,martin2008topological}. While periodic boundary conditions are commonly employed to approximate bulk behavior and facilitate momentum-space formulations~\cite{haldane,graphene-lattice}, open-boundary geometries enable the investigation of finite-size effects, edge-localized states, and bulk--boundary correspondence in topological systems~\cite{hatsugai1993chern,wimmer2010robustness}. Such finite geometries have become an important component of numerical studies of topological materials and lattice Hamiltonians, particularly for examining quantum dots, confined systems, and interface phenomena~\cite{wimmer2010robustness,martin2008topological,semenoff2008domain}. \ours builds upon these ideas by treating boundary conditions as modular investigations that can be applied independently of the underlying simulation method, allowing physically distinct finite geometries to be benchmarked within a unified simulation framework.

\paragraph{Quantum simulation techniques.}
The variational quantum eigensolver is one of the foremost techniques of interest for performing hybrid quantum-classical optimization~\cite{vqe}. Most work in the area has been focused on developing effective ansätze, such as the hardware-efficient ansatz~\cite{hardware-efficient-ansatz} or number- and excitation-preserving ansätze~\cite{vqe_ansatz}. VQE has been suggested as a benchmarking tool for fermionic Hamiltonians like the Hubbard model~\cite{vqe-benchmarking}. Quantum phase estimation~\cite{qpe} as well as its iterative variant~\cite{iqpe} has been of great interest as a foundational quantum algorithm. Variants have mostly focused on altering the initial state, e.g., using VQE to create it~\cite{iqpe-initial-state}. IQPE has been used to simulate the Hubbard model for benchmarking~\cite{hubbard_iqpe}.

\paragraph{Classical simulation techniques.}
Exact diagonalization~\cite{Weibe2008} remains the classical gold standard for verifying small-to-moderate size quantum many-body systems~\cite{Jung_2020}; however, its applicability is fundamentally limited by the exponential growth of the Hilbert space with system size. To scale beyond this limit, tensor-network methods have become the dominant classical approach for simulating low-energy properties of strongly correlated quantum systems, especially in one and quasi-one dimension~\cite{Schollwock2011DMRG}. Instead of materializing the full exponential-size state vector, DMRG approximates the ground state as a matrix product state (MPS). This approach has since been generalized to a family of tensor-network methods~\cite{Verstraete01032008}. In \ours, DMRG is run with the \texttt{ITensor} software library~\cite{Fishman_2022, tensorsnet-dmrg}, providing optimized, well-tested implementations.

\paragraph{Error mitigation.}
Near-term quantum devices operate without hardware-level error correction, so software techniques that reduce the impact of noise on a computed observable, without requiring additional physical qubits, have become central to extracting useful results from hardware~\cite{nisq}. Mitigation strategies broadly trade classical post-processing or additional circuit executions for improved accuracy. Zero-noise extrapolation~\cite{ZNE, ZNE_logical} amplifies a circuit's noise at controlled scales and extrapolates the resulting observable to the zero-noise limit; dynamical decoupling~\cite{DD, DD_fault_tolerance} inserts refocusing pulse sequences during idle qubit time to average out slowly-varying coherent noise~\cite{DD_IBM}; and
matrix-free measurement mitigation~\cite{mthree} calibrates and inverts a per-qubit readout confusion matrix to correct measured bitstring distributions~\cite{mthree_benchmarking}. \ours implements all three as independent, composable strategies applicable across its supported simulation methods, rather than relying on backend-specific mitigation implementations.
Rather than studying these techniques independently or only through device-level metrics, \ours exposes DD, M3, and ZNE through a common modular interface and evaluates their effects on application-level observables across parameterized Hamiltonian phase diagrams. This enables consistent comparisons among mitigation strategies, simulation methods, noise configurations, and hardware backends within the same end-to-end workflow.

\paragraph{Quantum benchmarking.}
\ours can be used to perform quantum benchmarking. Various approaches to benchmarking the performance of quantum computational tools have been proposed, primarily circuit-based approaches like randomized benchmarking~\cite{randomized-benchmarking} and quantum volume~\cite{quantum-volume}. More recent benchmarks have generalized these approaches to develop concepts like cycle benchmarking~\cite{cycle-benchmarking} and volumetric benchmarking~\cite{volumetric-benchmarking}. Our work slots into the idea of using Hamiltonian simulation for benchmarking. While benchmarking approaches have been developed over completely random Hamiltonians~\cite{random-hamiltonian}, we use specific problem Hamiltonians as proposed in the HamPerf~\cite{hamperf} framework. HamLib~\cite{hamlib} is a dataset containing a large suite of qubit-mapped Hamiltonians. QED-C~\cite{qed-c}, a quantum benchmarking library, supports a subset of HamLib Hamiltonians, but uses a circuit-focused approach for benchmarking specific individual Hamiltonians. In classical machine learning, phase-diagram predictions have been used to benchmark machine-learned interatomic potentials~\cite{ml-phase}.

\vspace*{0.8cm}
\section{Conclusion}

We have presented \ours, an open-source, approachable simulation library that facilitates the generation of phase diagrams for benchmarking using various classical and quantum simulation algorithms. We described our focus on modularity and our lattice-aware model-encoding framework, supporting a wide array of features such as open boundary conditions and band structure simulation. We highlighted our different execution modes, including classical benchmarking techniques and error mitigation for quantum simulation.

\ours is an open-source library and we greatly encourage future contributions to its development. Appendix~\ref{sec:contributions} discusses how to programmatically add new simulation methods and physical investigations to the library based on its orchestration structure. In particular, we believe an interesting future research direction would be the integration of a greater variety of tensor-network algorithms, such as those found in ITensors~\cite{Fishman_2022}, to allow for finer-grained classical comparisons.

\section*{Acknowledgments}
This work was performed as part of the WISER Solutions Launchpad program, with the first five authors listed as the WISER Research fellows. This research used resources of the National Energy Research Scientific Computing Center (NERSC), a Department of Energy Office of Science User Facility under Contract No. DE-AC02-05CH11231 using NERSC award DDR-ERCAP0036702. 

This manuscript has been coauthored by the Naval Nuclear Laboratory, operated by Fluor Marine Propulsion, LLC under contract No. 89233018CNR000004 with the U.S. Department of Energy. The United States Government retains and the publisher, by accepting the article for publication, acknowledges that the United States Government retains a non-exclusive, paid-up, irrevocable, world-wide license to publish, distribute, translate, duplicate, exhibit, and perform the published form of this manuscript, or allow others to do so, for United States Government purposes.

\hypersetup{urlcolor=black}
\bibliography{bibliography}

\hypersetup{urlcolor=magenta}
\appendix
\section{Paving the way for future contributions}
\label{sec:contributions}
We are cognizant of the fact that the landscape of quantum benchmarking is rapidly changing, and the capabilities and interest of certain quantum simulation techniques with respect to benchmarking may be radically different in the future. Furthermore, there may be new and specific phase diagrams generated through model-specific physical properties not supported by the library. To account for both of these possibilities, \ours is built on two modular frameworks, \texttt{Method} and \texttt{Investigation}. Future contributors can expand the library's benchmarking functionalities by adding new instances of either.

A \texttt{Method} is our framework for a simulation method, of which \ours currently has four instances: analytic, VQE, IQPE, and DMRG. A simulation method is scaffolded by three functions, which define how real-space, band-structure, and qubit-operator (e.g., HamLib) runs are handled given a model and its parameters, an observable to simulate, etc., with the only expectation being that they return the value of the simulated observable for the given parameter configuration. The structure within each function is left completely open for future contributors to handle.

An \texttt{Investigation} is our framework for a physical modification applied to a Hamiltonian before it is passed to a simulation method. An investigation is written against the generic lattice data a model produces, so the same investigation applies to any model compatible with it. While a \texttt{Method} determines how a Hamiltonian is solved, an \texttt{Investigation} determines how a model is physically specialized for a particular study. This abstraction is intentionally general: it receives the Hamiltonian data generated from a model and its parameter configuration, applies an additional model-specific transformation or constraint, and returns the final Hamiltonian to be simulated. In this way, investigations allow \ours to support physical studies that go beyond a standard parameter scan while preserving compatibility with the same analytic, variational, phase-estimation, and tensor-network backends.

As an example of the investigation framework, consider the Haldane model Semenoff mass. In the uniform Haldane model, the Semenoff mass is a staggered onsite potential that assigns opposite onsite energies to the two sublattices. If $\xi_i=+1$ on one sublattice and $\xi_i=-1$ on the other, as in Equation~\eqref{eq:haldane-hamiltonian}, the uniform mass contribution has the form
\begin{equation}
    H_M
    =
    \sum_i
    \xi_i M c_i^\dagger c_i .
\end{equation}
This mass competes with the complex next-nearest-neighbor Haldane hopping and controls whether the corresponding uniform system lies in the topologically nontrivial or trivial regime. The Semenoff mass investigation uses this fact to construct a finite topological-interface geometry by replacing the uniform mass parameter with a site-dependent radial profile.

Operationally, the investigation is applied after the lattice geometry and boundary conditions have been resolved, but before the Hamiltonian is passed to a \texttt{Method}. The geometry module first determines the retained sites, their real-space coordinates, and their sublattice labels. For an open-boundary finite flake, this means that hoppings leaving the retained set of sites have already been removed. The Semenoff mass investigation then computes the radial distance of each retained site from the selected dot center,
\begin{equation}
    r_i
    =
    \left\lVert
        \mathbf{r}_i-\mathbf{r}_0
    \right\rVert ,
\end{equation}
and assigns the local mass amplitude according to
\begin{equation}
    M(r_i)
    =
    \begin{cases}
        M_{\mathrm{in}},
        & r_i<R_{\mathrm{dot}},\\[4pt]
        M_{\mathrm{out}},
        & r_i\geq R_{\mathrm{dot}}.
    \end{cases}
    \label{eq:semenoff-investigation-profile}
\end{equation}
The resulting onsite term is
\begin{equation}
    H_M^{\mathrm{int}}
    =
    \sum_i
    \xi_i M(r_i)c_i^\dagger c_i .
    \label{eq:semenoff-investigation-term}
\end{equation}
The nearest-neighbor hopping and complex next-nearest-neighbor Haldane hopping terms are left unchanged. Thus, the investigation does not define a new lattice model from scratch; instead, it specializes the existing finite Haldane Hamiltonian by replacing the uniform Semenoff mass with a spatially structured one.

The physical purpose of this investigation is to distinguish different types of finite-boundary physics within the same Haldane framework. A hard-wall dot is produced by physically truncating the lattice and omitting hoppings beyond the boundary. A soft-confinement dot is produced by adding a scalar radial potential that raises the onsite energy outside an effective dot radius. The Semenoff mass investigation instead creates an internal boundary between two regions with different local Haldane mass parameters. By choosing $M_{\mathrm{in}}$ and $M_{\mathrm{out}}$ on opposite sides of the Haldane phase boundary discussed in the main text, one region can be locally topological while the other is locally trivial. The interface near $r=R_{\mathrm{dot}}$ is therefore not merely a potential wall; it is a boundary between two different local topological regimes.

After the investigation modifies the Hamiltonian, the resulting matrix is handled by the selected \texttt{Method} in exactly the same way as any other Hamiltonian generated by \ours. In analytic mode, the finite single-particle Hamiltonian is diagonalized directly. In a quantum-simulation workflow, the resulting fermionic Hamiltonian may instead be mapped to a qubit operator and passed to VQE, IQPE, or another supported method. This design ensures that the physical construction of the investigation is separated from the computational strategy used to evaluate it.

The Semenoff mass investigation also introduces additional observables that are useful for interpreting the resulting phase diagrams. Once the Hamiltonian is diagonalized, each eigenstate $|\psi_k\rangle$ has a site-resolved probability density
\begin{equation}
    \rho_i^{(k)}
    =
    \left|
        \langle i|\psi_k\rangle
    \right|^2,
    \qquad
    \sum_i \rho_i^{(k)}=1 .
\end{equation}
This density describes where the eigenstate is supported in real space. Region participation observables then summarize this spatial information by summing the density over physically meaningful masks. For example, an outer-edge participation measures the weight near the physical boundary of the finite flake, while a core participation measures the weight well inside the central dot region. For the Semenoff mass investigation, the most important region is the internal interface shell
\begin{equation}
    \mathcal{I}
    =
    \left\{
        i:
        \left|
            r_i-R_{\mathrm{dot}}
        \right|
        \leq w_{\mathrm{int}}
    \right\},
\end{equation}
where $w_{\mathrm{int}}$ is the chosen interface-shell width. The corresponding interface participation is
\begin{equation}
    P_{\mathrm{int}}^{(k)}
    =
    \sum_{i\in\mathcal{I}}
    \rho_i^{(k)} .
\end{equation}
A large value of $P_{\mathrm{int}}^{(k)}$ indicates that eigenstate $k$ is concentrated near the internal mass boundary rather than near the center of the dot or the physical outer edge.

These observables play different roles in the investigation. The energy spectrum identifies low-energy or in-gap candidate states. The site density reveals the detailed spatial structure of each eigenstate. The participation values reduce that spatial information to interpretable quantities, such as core, edge, or interface localization. For selected eigenstates, we additionally evaluate the probability current associated with a directed hopping bond $i\rightarrow j$,
\begin{equation}
    J_{i\rightarrow j}^{(k)}
    =
    -\frac{2}{\hbar}
    \operatorname{Im}
    \left[
        \left(\psi_i^{(k)}\right)^*
        H_{ij}
        \psi_j^{(k)}
    \right],
    \label{eq:bond-current}
\end{equation}
evaluated in units with $\hbar=1$ and signed so that $J_{i\rightarrow j}^{(k)} = -J_{j\rightarrow i}^{(k)}$. This probes whether a localized state exhibits organized circulation around the relevant boundary, consistent with a chiral edge mode. Together, these quantities allow the Semenoff mass investigation to test whether low-energy states arise from ordinary finite-size or confinement effects, or from the intentionally introduced change in local topological character.

From an API perspective, the Semenoff mass investigation demonstrates why \ours separates model definitions, methods, and investigations. The same base Haldane model can be run as a periodic bulk system, a hard-wall finite flake, a soft-confinement dot, or a topological-interface dot. The \texttt{Method} abstraction controls how each resulting Hamiltonian is solved, while the \texttt{Investigation} abstraction controls how the Hamiltonian is physically modified before solution. This makes the library extensible: future contributors can add new investigations that impose different spatial profiles, disorder patterns, boundary modifications, or model-specific constraints without needing to redesign the simulation backends.

\section{Exploring the Haldane-Hubbard model}
\label{sec:haldane-hubbard}
We focused our introduction to \ours on two physical models, both sitting on a honeycomb lattice: the Haldane model---a non-interacting foundational topological insulator---and the Hubbard model---an interacting model common as a quantum benchmark. \ours also implements the combination of these models, known as the Haldane-Hubbard model~\cite{haldane_hubbard}, which merges the interesting phase diagram structure and utility of the Haldane model with the potential quantum advantage gained through the simulation of the interacting nature of the Hubbard model.

The Haldane-Hubbard Hamiltonian can be written as
\begin{widetext}
\begin{equation}
    H = M\sum_{i,\sigma} \xi_i\, c_{i,\sigma}^\dagger c_{i,\sigma}
- t_1 \sum_{\langle i,j\rangle,\sigma} \left( c_{i,\sigma}^\dagger c_{j,\sigma} + \text{h.c.} \right)
- t_2 \sum_{\langle\langle i,j\rangle\rangle,\sigma} \left( e^{i\nu_{ij}\phi}\, c_{i,\sigma}^\dagger c_{j,\sigma} + \text{h.c.} \right)
+ U \sum_i c_{i,\uparrow}^\dagger c_{i,\uparrow} c_{i,\downarrow}^\dagger c_{i,\downarrow}
\end{equation}
\end{widetext}

In this appendix, we present an experiment generating a phase diagram of the Haldane-Hubbard model, which is another physical model we have built into \ours on a honeycomb lattice, over $U$ and $M$.

We diagonalize the Hamiltonian analytically for reference and execute DMRG classically, running $4$ sweeps with bond dimensions up to $200$, a cutoff of $10^{-9}$, and a packed initial state. We use a $2 \times 2$ parallelogram slice of a honeycomb lattice and vary both $M$ and $U$ over $[0,3]$ on a $13\times13$ grid. 

\begin{figure}[!t]
    \centering
    \includegraphics[width=\columnwidth]{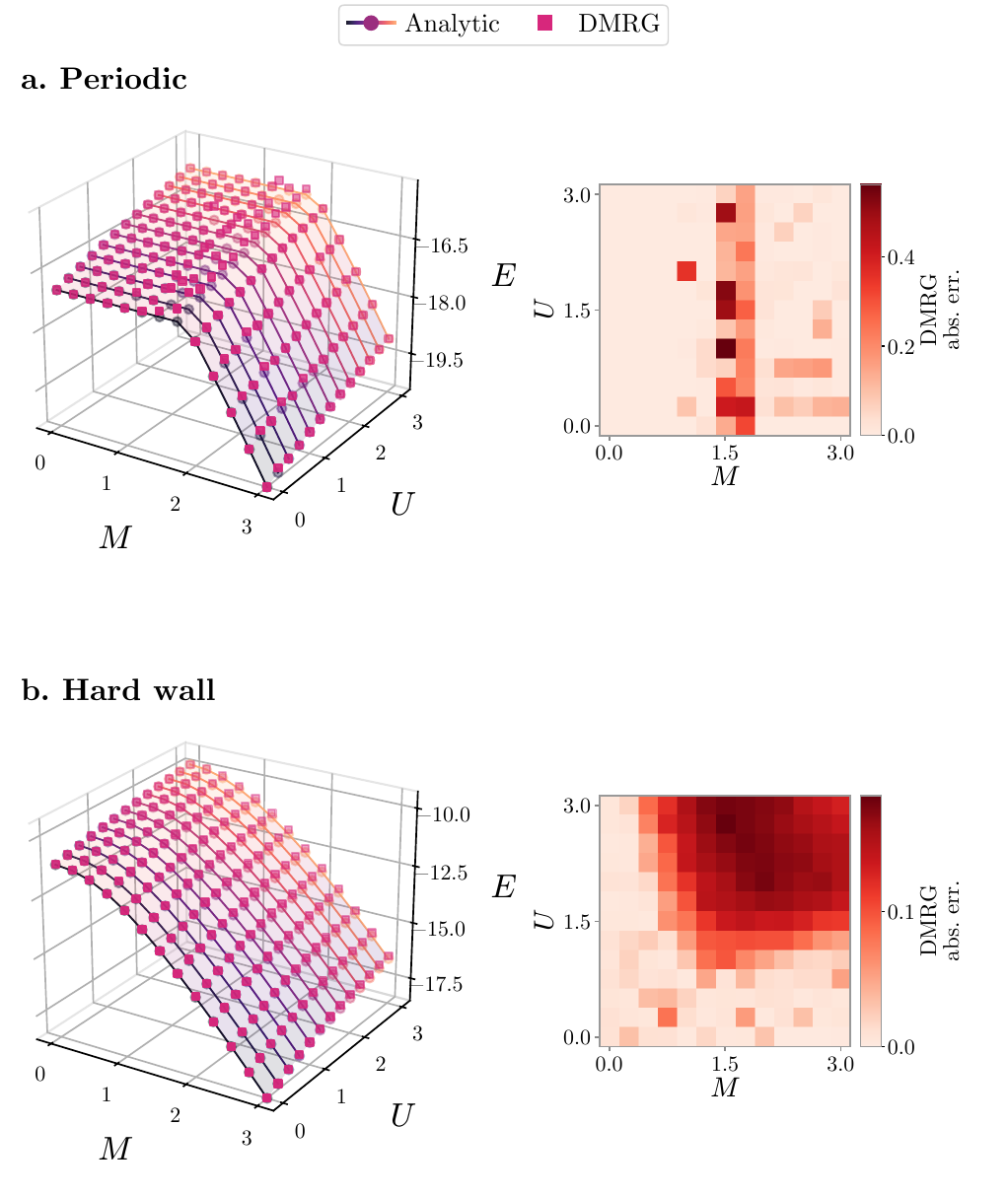}
    \caption{Ground-state energy of the Haldane-Hubbard model over mass and repulsion. The $2\times2$ honeycomb slice is swept over the Semenoff mass $M$ and the on-site repulsion $U$ on a $13\times13$ grid at $t_1=t_2=1$ and $\phi=\pi/4$, computed with \ours by exact diagonalization and DMRG, with row (a) periodic and row (b) hard-walled. Each large panel overlays the DMRG estimate on the exact surface, and the smaller panel gives its absolute error on its own color scale. The two boundaries distribute error differently rather than merely by amount, the periodic row concentrating a sharp stripe near $M \approx 1.5$ and the hard wall spreading a lower but broader plateau that still averages worse, $0.075$ against $0.051$.}
    \label{fig:haldane-hubbard-M-vs-U}
\end{figure}

The results are shown in Figure~\ref{fig:haldane-hubbard-M-vs-U}, whose two rows give the periodic lattice and the hard-wall lattice respectively. DMRG tracks the exact surface to a mean absolute error of $0.051$ under periodic boundaries and $0.075$ under the hard wall. Figure~\ref{fig:haldane-hubbard-M-vs-U} shows the two boundary conditions distributing their error differently, not merely by a different amount. Under periodic boundaries, error concentrates in a narrow stripe near $M \approx 1.5$ that spans nearly the full range of $U$, with a comparatively high peak confined to a small fraction of the grid. Under the hard wall, the peak error is lower---per the color scale---but spread across the entire large-$M$, large-$U$ corner of the scan. This is why the hard-wall configuration's mean absolute error ($0.075$) exceeds the periodic configuration's ($0.051$) even though its peak is the smaller of the two: a broad plateau of moderate error outweighs a sharp, narrow spike once averaged over the whole grid.

The two error patterns point to distinct physical origins rather than a single explanation for DMRG's accuracy across the sweep. The periodic system's narrow stripe at a fixed $M$ regardless of $U$ is consistent with a mass-driven near-degeneracy in the low-energy spectrum, which is the kind of close competition between candidate ground states that Section~\ref{sec:classical-benchmarking} notes is sensitive to the choice of initial MPS. The hard wall's broad large-$M$, large-$U$ region is consistent instead with edge-localized states; Section~\ref{sec:open-boundary-conditions} notes that an open-boundary system can host low-energy states inside the bulk gap, and these become most pronounced as $M$ approaches the topological phase boundary and the bulk gap narrows, where they compete with the interaction-driven correlations that grow with $U$. Even restricted to a purely classical comparison, DMRG's accuracy here depends on the boundary condition in a way a single global error bound would miss.

\begin{figure}[!t]
    \centering
    \includegraphics[width=\columnwidth]{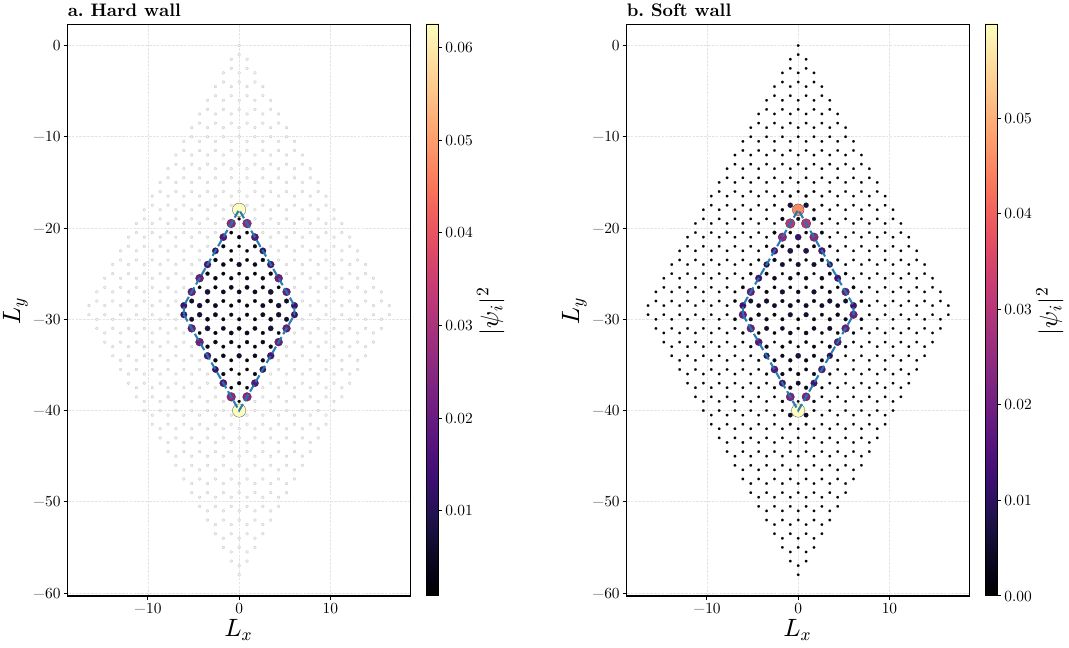}
    \caption{Site density of the Haldane-Hubbard model under two boundary conditions. The density $|\psi_i|^2$ is summed over the eight dominant boundary-weighted eigenstates near zero energy on a $20 \times 20$ honeycomb parent lattice with an induced $8 \times 8$ flake, computed with \ours by exact diagonalization. Panel (a) is a hard wall removing the outside sites, greyed out, and panel (b) is a soft confining potential of width $\xi=0.1$, with the dashed outline marking the boundary.}
    \label{fig:haldane-hubbard-flake-density}
\end{figure}

To further demonstrate the flexibility of \ours's boundary-condition framework, we apply the same hard-wall and soft-confinement constructions used for the Hubbard model to the Haldane-Hubbard model. Neither construction modifies the simulation workflow itself; each specializes the underlying Hamiltonian, so both apply unchanged to this more complex model while remaining fully compatible with \ours's existing simulation pipeline. Figure~\ref{fig:haldane-hubbard-flake-density} shows the hard-wall and soft-confinement site densities that this framework produces on the same parent lattice, the Haldane-Hubbard counterpart of Figure~\ref{fig:hubbard-flake-density}.

\section{Parallelism features of \ours}
\label{sec:parallelism}
Generating phase diagrams requires evaluating many independent method-parameter-cell combinations. For VQE and IQPE, each cell may additionally execute multiple independent stochastic repetitions at each point. \ours exploits this independence through task sharding, cell-level parallelism, and repetition-level parallelism. This section details the hierarchical parallelism capabilities of \ours which provided the large-scale simulation results described in Section~\ref{sec:experimental-evaluation}.

\paragraph{Task sharding.}
The phase diagram workload is partitioned into logical shards, each executed using the command-line options \texttt{--task-index} and \texttt{--task-count}. The latter option specifies the total number of shards, while
the former option identifies the current shard, indexed from zero. \ours flattens the method-parameter-cell combinations of the phase diagram into a single sequence of work items, and distributes them among the shards using round-robin indexing. Each shard therefore receives a
disjoint subset of the workload and can execute independently without
inter-shard coordination during the compute phase.

\ours does not create the shard processes itself; the shards are launched by an external launcher process. For example, in our SLURM deployment on NERSC's Perlmutter~\cite{perlmutter}, one scheduler task runs one \ours shard. Similarly, we can launch shard processes manually on a local machine.

\paragraph{Cell-level parallelism.}
Within each shard, \ours can distribute method-parameter-cell evaluations across a Joblib~\cite{joblib} process pool. The maximum number of concurrent evaluations is controlled by \texttt{QBP\_JOBS\_PER\_SHARD}. When this variable is not set, \ours determines the available CPU count from the process affinity mask and uses it to select the worker count. 

Cell-level parallelism is enabled on a per-method basis. Analytic diagonalization disables this parallelism because its evaluations are typically too inexpensive to amortize process-creation and serialization overhead. More computationally
intensive methods, including VQE, IQPE, and DMRG, can evaluate multiple
cells concurrently.

\paragraph{Repetition-level parallelism.}
For methods that perform independent repetitions, \ours can also parallelize repetitions within each cell. The repetition worker count may be set explicitly through \texttt{QBP\_REP\_JOBS} or automatically limited by the number of repetitions and the CPU capacity remaining after cell-level parallelism, preventing nested worker pools from oversubscribing available cores. Repetitions are executed serially when only one repetition is requested or when the resulting worker count is one.

VQE and IQPE can therefore use both levels of \ours parallelism: the outer Joblib pool evaluates independent cells, while an inner pool evaluates independent repetitions within each cell. DMRG uses \ours's
cell-level process pool, but each individual DMRG cell invokes the Julia implementation in a separate process and does not use \ours's
repetition-level pool. Analytic diagonalization is evaluated in-process.

\paragraph{Thread-level resource awareness.}
\ours exposes process-level worker controls but does not unconditionally override the threading policies of lower-level numerical libraries. When multiple \ours workers are used, the execution environment may set thread-count environment variables such as \texttt{OMP\_NUM\_THREADS} and \texttt{MKL\_NUM\_THREADS} to 1 to avoid spawning additional threads inside each worker, thereby separating \ours's portable process-level parallelism from environment-specific thread management.

\paragraph{Backend-aware execution.}
\ours disables local process-pool parallelism when the selected backend
represents remote quantum hardware. In this case, experiments are submitted
to the provider's external job queue, and local worker processes do not
directly control the concurrent execution of the quantum workloads. Local
simulators and classical methods can use the cell- and repetition-level
parallelism described above.

\paragraph{Progress tracking and restart.}
As each method-parameter-cell task completes, \ours appends its result to a progress
journal. When an interrupted execution is restarted, \ours replays the
existing journal and skips tasks that have already been recorded. Completed
work can therefore be reused after a preemption or time-limited allocation
without recomputing the corresponding cells. Journal entries are keyed by
method-parameter-cell tag, so a cell whose parameters change yields a different tag and is recomputed rather than served stale; resetting the journal outright is done with \texttt{--prepare-only}. The collection of progress
journals also forms the interface between independently executing shards and
the subsequent aggregation pass.

\end{document}